\documentclass[9pt,twoside,twocolumn]{pnas-preprint}
\usepackage{preprintarticle}
\definecolor{orange}{RGB}{255,127,0}
\begin{document}

\title{Direct detection of ultraheavy dark matter through strong gravitational scattering in large extra dimensions}

\author[a,1]{Dionysios P.~Theodosopoulos}
\author[b]{Manuel Ettengruber}
\author[a,c,d]{Katherine Freese}
\author[e,f]{Florian K{\"u}hnel}

\affil[a]{Weinberg Institute for Theoretical Physics, Department of Physics, The University of Texas at Austin, Austin, TX 78712, USA}
\affil[b]{Universit{\'e} Paris-Saclay, CNRS, CEA, Institut de Physique Th{\'e}orique, 91191 Gif-sur-Yvette, France}
\affil[c]{The Oskar Klein Centre, Department of Physics, Stockholm University, AlbaNova, SE-106 91 Stockholm, Sweden}
\affil[d]{Nordita, Stockholm University and KTH Royal Institute of Technology, Hannes Alfvéns väg 12, SE-106 91 Stockholm, Sweden}
\affil[e]{Arnold Sommerfeld Center, Ludwig-Maximilians-Universit{\"a}t, Theresienstr.~37, 80333 M{\"u}nchen, Germany}
\affil[f]{Fakult{\"a}t Physik, Technische Universit{\"a}t Dortmund, August-Schmidt-Str.~4, 44221 Dortmund, Germany}

\leadauthor{Theodosopoulos}

\significancestatement{Gravity is the only interaction dark matter (DM) is guaranteed to possess, yet in four dimensions it is far too weak to be detected in conventional direct-detection experiments. We show that this can change if gravity becomes stronger at microscopic distances. In the Arkani-Hamed--Dimopoulos--Dvali model, a well-motivated realization of short-distance gravitational enhancement in which gravity also propagates through extra dimensions, ultraheavy DM near the Planck mass, $m_\chi\sim10^{19}\,\mathrm{GeV}$, can produce observable nuclear recoils in underground direct-detection targets and paleodetectors. We find that such scattering can generate detectable multiscatter signals in experiments such as XENON1T. We also project the sensitivity of paleodetectors---ancient minerals that have recorded nuclear-recoil tracks over billion-year timescales---which extend the reach of direct detection to larger DM masses.}

\authorcontributions{D.T., M.E., K.F., and F.K.~designed research; D.T. performed research; D.T., M.E., K.F., and F.K.~wrote the manuscript}
\authordeclaration{The authors declare no competing interests.}
\correspondingauthor{\textsuperscript{1}To whom correspondence should be addressed. E-mail: d.theodosopoulos@utexas.edu}

\keywords{Dark Matter $|$ Extra Dimensions $|$ Direct Detection}

\begin{abstract}
\boldmath

We propose searches for ultraheavy dark matter (DM) particles near the Planck mass $\sim 10^{19}$ GeV in underground direct detection experiments through gravitational interactions alone. 
Whereas four-dimensional gravity is too weak to produce observable nuclear recoils, gravity enhanced at microscopic distances can make them detectable. We study DM–nucleus interactions in the Arkani-Hamed--Dimopoulos--Dvali (ADD) 
model, in which gravity propagates through $n$ large extra spatial dimensions in addition to the ordinary four dimensions.  
For $n = 2$, we reinterpret XENON1T’s published multiscatter search and estimate that XENON1T is sensitive  to a six-dimensional gravitational scale up to $M_6\sim15\,\mathrm{TeV}$ for DM masses up to  $m_\chi\sim10^{17}\,\mathrm{GeV}$. 
Paleodetectors could reach DM masses of $\sim10^{23}\,\mathrm{GeV}$;  e.g., 
at $m_\chi\sim10^{22}\,\mathrm{GeV}$, gypsum paleodetectors could probe $M_6\sim100\,\mathrm{TeV}$. 
Our results establish a new route to probing ultraheavy DM and enhanced gravity at microscopic distances through gravitational interactions alone.

\end{abstract}

\dates{This manuscript was compiled on \today}
\preprintnumbers{UT-WI-41-2026,\quad NORDITA-2026-114}
\onecolumn
\addtolength{\oddsidemargin}{3mm}
\maketitle
\noindent\begin{minipage}[t]{0.66\textwidth}
\vspace{0pt}
\abscontent
\setlength{\parindent}{12pt}
\noindent Dark matter (DM) is estimated to constitute about 84\% of the matter in the Universe~\cite{Planck:2018vyg}. Its gravitational interactions are firmly established through astrophysical and cosmological observations, while it may also possess nongravitational interactions with ordinary matter. However, despite extensive experimental searches, the microscopic nature of DM and any such nongravitational interactions remain unknown. Conventional DM direct-detection  experiments primarily search for nuclear recoils generated by weak or feeble particle interactions, whereas scattering through four-dimensional gravity is far too weak to be observable. Gravity, however, is the only interaction that DM is guaranteed to possess. A direct-detection strategy based solely on the gravitational interaction would therefore probe dark sectors independently of their nongravitational interactions. Previous proposals for gravitational direct detection have focused on measuring the correlated mechanical impulse produced by an ultraheavy (Planck-scale) DM object traversing an array of precision force sensors~\cite{Carney:2019pza}. Here we show that, if gravity is enhanced at short distances, DM near the Planck mass can instead produce observable nuclear recoils in conventional direct-detection targets and paleodetectors.

The characteristic gravitational scale inferred from four-dimensional Newtonian gravity is the Planck mass, $M_{\rm Pl}=G_N^{-1/2}\simeq 1.2\times10^{19}\,{\rm GeV}/c^2$. Its enormous value accounts for the weakness of gravitational interactions between particles and renders gravitational scattering undetectable in conventional direct-detection experiments and paleodetectors. However, the identification of $M_{\rm Pl}$ with the fundamental scale of gravity assumes that gravity remains unmodified over the enormous hierarchy between experimentally tested distances and the Planck length, $\ell_{\rm Pl}\sim10^{-33}\ {\rm cm}$. Laboratory measurements probe gravity down to microscopic length scales that are still vastly larger than $\ell_{\rm Pl}$. It is therefore possible for gravity to become substantially stronger at shorter distances while reproducing ordinary Newton/Einstein gravity on experimentally tested macroscopic scales.

In this work, we consider the Arkani-Hamed--Dimopoulos--Dvali (ADD) model~\cite{Arkani-Hamed:1998jmv,Arkani-Hamed:1998sfv}, a well-motivated realization of short-distance gravitational enhancement in which the fundamental gravitational scale can lie far below $M_{\rm Pl}$. In this scenario, gravity propagates through $n$ compact extra spatial di-\par
\end{minipage}\hfill
\begin{minipage}[t]{157pt}
\vspace{0pt}
\preprintsidebar
\end{minipage}\par
\twocolumn
\noindent mensions in addition to the usual three spatial dimensions, whereas Standard Model fields are confined to the three spatial dimensions. The fundamental gravitational scale $M_D$ in $D=4+n$ dimensions can then be much smaller than $M_{\rm Pl}$, with the apparent weakness of four-dimensional gravity arising from the volume of the compact extra dimensions. In the ADD framework the extra dimensions are large compared with the fundamental gravitational length scale $M_D^{-1}$. At separations smaller than the compactification radius $R_n$, gravitational flux propagates through all spatial dimensions and the potential between two masses scales as
\begin{equation}
    V(r)
        \propto
            -\frac{m_\chi m_N}
            {M_D^{n+2}r^{n+1}}\, ,
            \qquad r\ll R_n\, ,
\end{equation}
which can greatly exceed the ordinary Newtonian interaction.
At distances $r\gg R_n$, the extra dimensions are no longer resolved and the usual four-dimensional Newtonian potential is recovered. The ADD framework admits explicit realizations in ultraviolet theories, such as string theory \cite{Antoniadis:1998ig}. Existing laboratory, collider, astrophysical, and cosmological observations constrain the compactification radii and the fundamental gravitational scale $M_D$ \cite{ParticleDataGroup:2024cfk}. Collider searches for missing-momentum signatures bound $M_D \gtrsim \mathcal{O}(10)\ {\rm TeV}$  \cite{ATLAS:2021kxv,CMS:2021far}, while astrophysical observations can provide stronger constraints for a small number of extra dimensions. In particular, the neutron-star analysis of Ref.~\cite{Hannestad:2003yd} implies $M_D \gtrsim 90.2~(7.5)\ {\rm TeV}$ for $n = 2$~(3), in the convention adopted here. These decay-based astrophysical bounds can, however, be weakened if Kaluza--Klein (KK) gravitons decay predominantly into non-Standard-Model states, as may occur, for example, in models containing hidden sectors localized on other 3-branes \cite{Arkani-Hamed:1998sfv}.

Independently of extra-dimensional constructions, a lower gravitational cutoff can arise through the ``species scale'' of gravity~\cite{Dvali:2007hz,Dvali:2007wp}. In a theory containing $N$ particle species, quantum-field-theoretic and black-hole arguments imply a gravitational cutoff $M_{\rm f}\sim M_{\rm Pl}/\sqrt{N}$. This result does not require extra dimensions and does not by itself determine the short-distance gravitational potential. Interestingly, ADD admits a four-dimensional interpretation of the same scaling: the higher-dimensional graviton appears as a tower of KK modes. The number of KK states below $M_D$ scales as $N_{\rm KK} \sim (M_D R_n)^n$~\cite{Dvali:2009ks}, so that the ADD relation $M_{\rm Pl}^2\sim M_D^{n+2}R_n^n$~\cite{Arkani-Hamed:1998jmv} can be written as $M_{\rm Pl}^2\sim N_{\rm KK}M_D^2$. Thus, the KK tower provides a higher-dimensional realization of the species scaling $M_D\sim M_{\rm Pl}/\sqrt{N_{\rm KK}}$.

For sufficiently massive DM, the enhanced interaction is no longer a weak perturbation and cannot be reliably described by the Born approximation \cite{Clarke:2026cdl}. Instead, the DM--nucleus encounter enters a classical strong-scattering regime in which the nuclear trajectory can undergo large deflections. We focus on compact ultraheavy DM objects with masses near the four-dimensional Planck scale~\cite{Blanco:2021yiy}, including horizonless configurations with radii larger than their higher-dimensional Schwarzschild radii and black-hole-like objects with an event horizon \cite{Ettengruber:2025kzw, Ettengruber:2026jrc}.  
For trajectories whose distance of closest approach remains well outside the object's physical surface or event horizon, the scattering is governed by the exterior ADD gravitational field and is largely independent of the microscopic nature of the DM object. Pointlike particles are not considered as a distinct case, since at masses near the four-dimensional Planck scale their higher-dimensional Schwarzschild radius exceeds their Compton wavelength, indicating that they should instead be treated as black holes.

In this work, we derive the classical DM--nucleus trajectories in the ADD potential and identify a critical impact parameter separating scattering trajectories from trajectories that reach the DM surface, interior, or event horizon. We obtain the corresponding nuclear-recoil spectrum and show that a single DM transit can produce multiple observable recoils along its path through a detector. This multiscatter topology differs qualitatively from the isolated recoil events targeted in standard weakly interacting massive particle (WIMP) searches. Our analysis assumes that the observable signal is generated by the gravitational ADD DM--nucleus interaction. Additional interactions between DM and Standard Model particles may nevertheless be present. Such interactions do not affect our predictions provided that they produce substantially fewer observable recoils than the ADD gravitational interaction and do not appreciably modify the DM trajectory, its propagation through the overburden, or the structure of the DM object. If additional interactions
also generate multiple detectable recoils, their contribution would be model dependent and could modify or enhance the gravitational signal considered here. Overall, we show that strong gravitational scattering can bring ultraheavy DM within reach of conventional direct-detection technology, and project the sensitivity of paleodetectors to this previously unexplored interaction.  We also identify the regions of DM mass and fundamental gravitational scale that can be probed through gravity alone within the classical regime.

We use \(\hbar=c=1\). The special case \(n = 1\) and an optimistic scenario for scattering with a horizonless DM object are discussed in the \mbox{Supporting Information} (SI) \mbox{Appendix}.

\section*{Dark matter--nucleus gravitational scattering in large extra dimensions}

This section develops the theoretical framework for classical gravitational scattering between ultraheavy DM and nuclei in the ADD scenario. We consider compact ultraheavy DM objects, including horizonless configurations whose radii exceed their higher-dimensional Schwarzschild radii, as well as black holes with event horizons. We first review the short-distance gravitational potential in large extra dimensions, then derive the classical scattering trajectories and the critical orbit that separates exterior scattering from trajectories that reach the DM object. We next obtain the strong gravitational scattering cross section, and finally identify the conditions under which the classical and exterior-scattering descriptions are valid for compact ultraheavy DM. 

We focus on scenarios with $n\geq2$ equal-sized extra spatial dimensions. 
A single compact extra dimension remains allowed in principle; laboratory tests of gravity constrain the corresponding compactification radius to $R_1 \lesssim 44\ \mu\mathrm{m}$~\cite{Kapner:2006si}. In our convention, $M_{\rm Pl}^2 = 8\pi R_1M_5^3$, implying $M_5 \gtrsim 3\times10^5~{\rm TeV}$.\footnote{If the sizes of the extra dimensions are hierarchical and a single largest extra dimension dominates the phenomenology, that dimension is compatible with current experiments as long as $M_{D} \geq 10\,\mathrm{TeV}$.} This limit is approximately two orders of magnitude stronger than the most stringent astrophysical constraints on $M_5$ reported in Refs.~\cite{ParticleDataGroup:2024cfk, Hannestad:2003yd}. Moreover, as we show in the SI Appendix, investigating DM--nucleus scattering for $n=1$ over the DM mass ranges accessible to conventional direct-detection experiments and paleodetectors requires quantum scattering techniques (beyond the classical scattering studied in this paper), even at the smallest value of $M_5$ allowed by laboratory gravity tests, with the finite size of the target nuclei included where necessary. A comprehensive treatment of this regime is therefore beyond the scope of this paper. We therefore restrict our phenomenological analysis to $n\geq2$.

\subsection*{Gravity in large extra dimensions}

We consider the ADD framework with $n$ flat extra spatial dimensions compactified on a torus of common radius $R_n$~\cite{Arkani-Hamed:1998jmv,
Arkani-Hamed:1998sfv,Antoniadis:1998ig}. Standard Model fields are localized on a three-dimensional brane, whereas gravity propagates through the full $D$-dimensional bulk, where $D = 4 + n$. We define the $D$-dimensional Newton constant as
\begin{equation}
    G_{4+n}
    \equiv
    \frac{(2\pi)^n}{8\pi M_D^{n+2}}\, ,
    \label{eq:GD_definition}
\end{equation}
where \(M_D\) is the $D$-dimensional fundamental gravitational scale. At distances much larger than the compactification radius, $R_n$, the gravitational field is effectively four dimensional. Dimensional reduction gives
\begin{equation}
    G_N=\frac{G_{4+n}}{(2\pi R_n)^n},~M_{\rm Pl}^2 = 8\pi (R_n)^n M_D^{n+2}\, ,\label{eq:Planck_relation}
\end{equation}
where \(M_{\rm Pl}=G_N^{-1/2}\) is the (unreduced) Planck mass.

At separations $r\ll R_n$, gravitational flux explores all of the spatial dimensions. In the weak-field limit, where relativistic corrections to the gravitational field can be neglected, the potential energy between a DM object of mass $m_\chi$ and a brane-localized nucleus of mass $m_N$ is \cite{Emparan:2008eg}
\begin{align}
	V_n(r)
		&=
			-\frac{\kappa_n}{M_D^{n+2}}
			\frac{m_\chi m_N}{r^{n+1}}\, ,
	\label{eq:ADD_potential}\\[1mm]
	\kappa_n
		&\equiv
			\frac{(2\pi)^n}{(n+2)\Omega_{n+2}}\, ,
	&
	\Omega_k
		&=
			\frac{2\pi^{(k+1)/2}}{\Gamma[(k+1)/2]}\, .
	\nonumber 
\end{align}
The ordinary Newtonian potential is recovered for $r\gg R_n$. The scattering events relevant for direct DM detection lie in the regime $r\ll R_n$, as demonstrated below, and we therefore do not consider the transition region $r\sim R_n$.

For sufficiently massive DM~\cite{Blanco:2021yiy}, the enhanced gravitational interaction can become nonperturbative, such that the scattering phase shifts are no longer small and the Born approximation becomes inadequate. We therefore treat the relative DM--nucleus motion classically. Whenever the distance of closest approach remains well outside the object's physical surface or event horizon, the scattering is governed entirely by the exterior potential in~\eqref{eq:ADD_potential} and is insensitive to the object's internal structure. We restrict our analysis to the regime in which both the classical approximation and this exterior-potential description are valid, and establish the validity conditions below.

\subsection*{Strong scattering and the critical orbit}

We consider the relative motion of a compact DM object and a target nucleus interacting through the ADD gravitational potential in \eqref{eq:ADD_potential}. In the center-of-mass (CM) frame, the conserved energy and angular momentum of the relative motion are $E=\mu_N v^2/2$ and $L=\mu_N b v$, respectively, where $\mu_N=m_\chi m_N/(m_\chi+m_N)$ is the reduced mass, $v$ is the asymptotic relative velocity, and $b$ is the impact parameter.

In the parameter space of interest, $m_{\chi} \gg m_{N}$. Hence, the CM frame approximately coincides with the rest frame of the DM particle, in which the target nucleus approaches the latter with asymptotic velocity $v$.\footnote{We return to the laboratory frame when discussing experimental signatures.}   

Introducing $u\equiv1/r$, where $r$ denotes the separation between the DM object and the target nucleus, energy conservation gives the orbit equation
\begin{equation}
	\left(\frac{{\rm d}u}{{\rm d}\phi}\right)^{\!2}
		=
			\frac{1}{b^2}-u^2
			+\frac{\alpha_n}{b^2}u^{n+1}\, ,
	~
	\alpha_n(v)
		\equiv
			\frac{2\kappa_n(m_\chi+m_N)}
			{M_D^{n+2}v^2}
            \, .
	\label{eq:orbit_equation}
\end{equation}
The distance of closest approach, $r_{\min}$, is determined by the radial turning-point condition $\dot r=0$. Imposing this condition, \eqref{eq:orbit_equation} implies
\begin{equation}
    r_{\min}^{n+1}-b^2r_{\min}^{n-1}+\alpha_n(v)=0\, .
    \label{eq:rmin}
\end{equation}
For a particle incident from infinity, the physical $r_{\min}$ corresponds to the largest positive root of this equation. For $n\geq 2$, a positive root exists only for $b\geq b_{\text{crit}}$, where the critical impact parameter is
\begin{equation}
    b_{\rm crit}
		=
			\left[
				\frac{\mathcal B_n(m_\chi+m_N)}
				{M_D^{n+2}v^2}
			\right]^{\frac{1}{n+1}}
             ,\;
            \mathcal B_n
		\equiv
			\kappa_n
			\frac{(n+1)^{(n+1)/2}}
			{(n-1)^{(n-1)/2}}\, .
            \label{eq:bcrit}
\end{equation}
For $b > b_{\rm crit}$, \eqref{eq:rmin} has two positive roots. At $b = b_{\rm crit}$, these roots merge and the trajectory asymptotically approaches an unstable circular orbit of radius
\begin{equation}
    r_{\rm crit}
		=
			b_{\rm crit}
			\sqrt{\frac{n-1}{n+1}}\, .
    \label{eq:rcrit}
\end{equation}
Although the deflection becomes arbitrarily large near the critical orbit, the gravitational field remains nonrelativistic:
\begin{equation}
	\frac{|V_n(r_{\rm crit})|}{\mu_N}
		=
			\frac{v^2}{n-1}\ll1\, ,
	~
	v_\phi(r_{\rm crit})
		=
			v\sqrt{\frac{n+1}{n-1}}\ll1\, .
	\label{eq:weak_field_critical}
\end{equation}
The relative velocity $v$ is nonrelativistic according to the Standard Halo Model~\cite{Baxter:2021pqo}. Thus, strong scattering arises from the prolonged interaction near an unstable orbit rather than from a relativistically strong gravitational field.

For $b > b_{\rm crit}$, the nucleus reaches $r_{\min}$ and subsequently escapes to infinity. For \(b < b_{\rm crit}\), no exterior turning point exists. Such a trajectory reaches the surface or interior of a horizonless DM object, where its subsequent evolution depends on the object's internal structure and possible dissipative processes, or crosses the event horizon of a black hole and is captured. Because the outcome of these subcritical trajectories cannot be determined from the exterior gravitational field alone, we exclude them from the model-independent exterior scattering signal and restrict the analysis below to $b>b_{\rm crit}$.

For the exterior scattering trajectories, the orbital angle accumulated between the turning point and infinity is
\begin{equation}
	\phi_\infty^{(n)}(b,v)
		=
			\int_{r_{\min}}^\infty
			\frac{b\,{\rm d}r}
			{r^2\sqrt{
				1-\dfrac{b^2}{r^2}
				+\dfrac{\alpha_n(v)}{r^{n+1}}
			}} \, .
	\label{eq:phi_infinity}
\end{equation}
With the definitions
\begin{equation}
    x\equiv b/b_{\rm crit} \, \,\,\,\,\,\,\,\, {\rm and} \,\,\,\,\,\,
    y \equiv b/r \, ,
\end{equation}
and for $x > 1$ (i.e., $b > b_{\rm crit}$), the expression above can be written as
\begin{equation}
	\phi_\infty^{(n)}(x)
		=
			\int_0^{y_{\max}^{(n)}(x)}
			\frac{{\rm d}y}{
				\sqrt{
					1-y^2
					+\frac{2\kappa_ny^{n+1}}{\mathcal{B}_nx^{n+1}}
				}
			}\, ,
	\label{eq:phi_infinity_x}
\end{equation}
where $y_{\max}^{(n)}(x)$ is the smallest positive root of
\begin{equation}
	1-\left[y_{\max}^{(n)}\right]^2
		+\frac{2\kappa_n}{\mathcal{B}_nx^{n+1}}
		\left[y_{\max}^{(n)}\right]^{n+1}
		=
			0\, .
	\label{eq:ymax_main}
\end{equation}

The nucleus can execute one or more revolutions (windings) around the DM object before escaping. The unwrapped deflection angle, which retains the total accumulated angular deflection including any multiple windings around the DM object, is \(\Delta_n(x)=2\phi_\infty^{(n)}(x)-\pi\). Because $\Delta_n$ can exceed $2\pi$, it must be distinguished from the physical angle between the incoming and outgoing momenta \(\Theta_n(x)=\arccos[\cos\Delta_n(x)]\in[0,\pi]\). For a given physical scattering angle $\Theta$, the corresponding unwrapped deflections fall into two families, $\Delta_n = \Theta + 2k\pi$ or $\Delta_n = 2\pi -\Theta+2k\pi$, with $k = 0,1,\ldots$ the winding number. As $x\rightarrow1^+$, or equivalently $b\rightarrow b_{\rm crit}^+$, the unwrapped deflection diverges logarithmically, \(\Delta_n(x)=-\ln(x-1)/\sqrt{n-1}+\mathcal O(1)\), allowing the nucleus to execute arbitrarily many windings around the DM object before escaping.

\subsection*{Cross Section for Strong Gravitational Scattering}
The classical deflection derived above determines the momentum
transferred to the target nucleus. 
Because $\Delta_n$ can exceed $2\pi$ near the critical orbit, it does not generally coincide with the physical angle between the incoming and outgoing momenta.
The momentum transfer to the DM particle, $\vec q\equiv\vec p_{\chi,f}-\vec p_{\chi,i}$, is nevertheless unambiguously determined by
\begin{equation}
    \vec{q}^{\mspace{4mu}2}(x,v)
    =
    4\mu_N^2v^2
    \sin^2\!\left[\frac{\Delta_n(x)}{2}\right].
    \label{eq:q_exact}
\end{equation}
Since the momentum transfer is invariant under Galilean boosts, the recoil energy of a nucleus initially at rest in the laboratory frame is
\begin{equation}
    E_R(x,v)
    =
    \frac{\vec{q}^{\mspace{4mu}2}(x,v)}{2m_N}
    =
    \frac{2\mu_N^2v^2}{m_N}
    \cos^2\!\phi^{(n)}_\infty(x)\, ,
    \label{eq:ER_exact}
\end{equation}
with the kinematic endpoint
\begin{equation}
    E_R^{\rm max}(v)
    =
    \frac{2\mu_N^2v^2}{m_N}
    \simeq 2m_Nv^2\, ,
    \label{eq:ERmax}
\end{equation}
where the final expression applies for $m_\chi\gg m_N$.

For a central interaction, trajectories with impact parameters between $b$ and $b+{\rm d}b$ contribute an area element ${\rm d}\sigma = 2\pi b\,{\rm d}b$. Because $E_R(x,v)$ is generally nonmonotonic in $x$, its inverse consists of multiple branches $x_j(E_R,v)$. The differential recoil cross section is therefore
\begin{equation}
    \frac{{\rm d}\sigma_N}{{\rm d}E_R}
    =
    2\pi b_{\text{crit}}^2
    \sum_{j\in\mathcal{J}(E_R,v)}
    \!x_j
    \left|
        \frac{\partial x_j}{\partial E_R}
    \right|,
    \label{eq:dsigma_exact}
\end{equation}
where $\mathcal{J}(E_R,v)$ is the set of inverse branches satisfying $x_j(E_R,v)>1$, or equivalently $b_j(E_R,v)>b_{\rm crit}(v)$. Note that the set of inverse branches $\mathcal{J}(E_R,v)$ contains branches from both phase families, $\Delta_n = \Theta+2k\pi$ and $\Delta_n = 2\pi-\Theta+2k\pi$. The sum over branches is essential because, near $b_{\rm crit}$, the nucleus can execute one or more revolutions around the DM object before escaping, allowing several impact parameters to produce the same recoil energy.

To evaluate \eqref{eq:dsigma_exact} numerically, we divide $E_R(x,v)$ into successive monotonic intervals in $x$, determine the corresponding inverse branches $x_j(E_R,v)$, and sum their contributions explicitly. The convergence of this branch sum follows from the near-critical behavior $\Delta_n(x)\simeq-\ln(x-1)/\sqrt{n-1}$. At fixed $E_R$, branches belonging to the same phase family, $\Delta_n=\Theta+2k\pi$ or $\Delta_n = 2\pi-\Theta+2k\pi$, and differing by one additional complete winding around the critical orbit satisfy $\Delta_n(x_{k+1})-\Delta_n(x_k)=2\pi$. Using the near-critical form of $\Delta_n(x)$, we obtain $(x_{k+1}-1)/(x_k-1)\simeq e^{-2\pi\sqrt{n-1}}$. Moreover, at fixed $E_R$, $\left|\partial x_k/\partial E_R\right|\propto x_k-1$ and $x_{k+1}/x_k\to1$ as $x_k\to1$. Thus, the ratio of contributions to \eqref{eq:dsigma_exact} from successive windings within a given phase family satisfies
\begin{equation}
    \frac{x_{k+1}\left|\partial x_{k+1}/\partial E_R\right|}
    {x_k\left|\partial x_k/\partial E_R\right|}
        \simeq e^{-2\pi\sqrt{n-1}}
            \left[1+\mathcal{O}(x_k-1)\right].
\end{equation}
The higher-winding branches are therefore exponentially suppressed, ensuring rapid convergence of the branch sum.

The corresponding total cross section for recoils above a threshold $E_{\rm th}$ is most conveniently written as
\begin{equation}
    \sigma_N(v;E_{\rm th})
    =
    2\pi b_{\text{crit}}^2(v)
    \int_{1}^\infty
    {\rm d}x\;x\,
    \Theta_H\!\left[E_R(x,v)-E_{\rm th}\right],
    \label{eq:sigma_threshold_exact}
\end{equation}
where $\Theta_H$ is the Heaviside function. \eqref{eq:sigma_threshold_exact} automatically includes all orbiting branches while excluding trajectories that reach the DM surface, interior, or event horizon.

In the ultraheavy limit $m_\chi\gg m_N$, the dimensionless integral in \eqref{eq:sigma_threshold_exact} depends only on $n$, the target nucleus, $v$, and $E_{\rm th}$. At fixed values of these quantities, the cross section scales as $\sigma_N\propto b_{\rm crit}^2$, giving
\begin{align}
	\sigma_N
		&\propto
			M_D^{-2(n+2)/(n+1)}
			m_\chi^{2/(n+1)}\, ,
	\\[2mm]
	\frac{\rho_\chi v}{m_\chi}\sigma_N
		&\propto
			M_D^{-2(n+2)/(n+1)}
			m_\chi^{-(n-1)/(n+1)}\, ,
	\label{eq:scalings_main}
\end{align}
where we have used \eqref{eq:bcrit}.
Count rates in detectors are proportional to the quantity in \eqref{eq:scalings_main}.
This second relation shows that, despite the increasing gravitational cross section with $m_\chi$, the detectable scattering rate decreases with $m_\chi$ because the DM flux falls as $1/m_\chi$.

\subsection*{Dark Matter Compactness and Regime of Validity}

We investigate the conditions that define the regime in which the strong-scattering calculation is simultaneously classical, insensitive to the microscopic structure of the compact DM object, and governed by the higher-dimensional ADD gravitational field.

The strong-scattering treatment developed above is valid when the relative DM--nucleus motion can be described classically rather than quantum mechanically. We quantify this condition by requiring the characteristic angular momentum associated with the critical orbit, $\ell_{\rm crit}\equiv b_{\rm crit}/\bar{\lambda}_{\rm dB}$, to satisfy $\ell_{\rm crit}>\zeta$, with $\zeta\gg1$, where  $\bar{\lambda}_{\rm dB}=1/(\mu_N v)$ is the reduced de Broglie wavelength of the relative motion. Thus, many partial waves contribute to the scattering. In the limit
$m_\chi\gg m_N$, this condition implies
\begin{equation}
    m_\chi
    >
    \frac{\zeta^{n+1}}{\mathcal B_n}
    \frac{M_D^{n+2}}
         {m_N^{n+1}v^{n-1}}\, .
    \label{eq:classical_mass_threshold_general}
\end{equation}

The classical strong-scattering regime therefore requires sufficiently large DM masses, naturally selecting the ultraheavy-DM parameter space. 
For example, for $n = 2$, $\zeta=10$, $M_6 = 10~{\rm TeV}$, and $v=220~{\rm km/s}$, the classicality condition for scattering from xenon requires $m_\chi\gtrsim4\times10^{15}~{\rm GeV}$.

For the numerical results of the next section, we adopt $\zeta=10$. To motivate this choice, we consider the relative cross-section variation associated with the impact-parameter spacing between adjacent partial waves. In the semiclassical limit, the impact-parameter spacing is $\Delta b\approx\bar{\lambda}_{\rm dB}$. Thus, a na{\"i}ve geometric estimate yields $\Delta\sigma/\sigma\sim1/\ell_{\rm crit}$, which for $\zeta=10$ implies $\Delta\sigma/\sigma\lesssim0.1$. This corresponds to a relative variation $\sim10\%$ for $\ell_{\rm crit}\sim10$, decreasing for larger $\ell_{\rm crit}$, and suggests that $\zeta=10$ is a reasonable benchmark for applying the classical approximation. This estimate does not account for partial-wave interference or quantum effects near the critical orbit and should not be interpreted as a quantitative uncertainty on the cross section. A quantitative determination of the quantum corrections would require a dedicated semiclassical partial-wave calculation, which is beyond the scope of this work.

At such large masses, the DM object cannot be a pointlike quantum particle. For a pointlike quantum state, the transition to a black hole-like description roughly happens when the reduced Compton wavelength, $\bar{\lambda}_\chi=1/m_\chi$ becomes smaller than 
the Schwarzschild--Tangherlini radius in $D=4+n$ dimensions, 
$r_{\rm s}=[2\kappa_n m_\chi/M_D^{n+2}]^{1/(n+1)}$, which is associated with the object's mass, $m_\chi$.
This condition implies 
$m_\chi>M_D/(2\kappa_n)^{1/(n+2)}$. 
This relation should be interpreted as a semiclassical crossover rather than a sharp quantum-gravity threshold. Nevertheless, it shows that an object with $m_\chi\gg M_D$ cannot consistently be both pointlike and horizonless.

The ultraheavy DM considered here must therefore be described either as an extended horizonless object with physical radius $R_\chi>r_{\rm s}$, or as a black hole with event-horizon radius $r_{\rm s}$.

For black-hole DM, an exterior scattering trajectory requires the distance of closest approach to remain outside the event horizon, $r_{\min}>r_{\rm s}$. The smallest distance of closest approach among exterior trajectories is $r_{\rm crit}$, which, in the limit $m_\chi\gg m_N$, satisfies $r_{\rm crit}=r_{\rm s}[(n-1)/(2v^2)]^{1/(n+1)}$. For Galactic velocities $v\sim10^{-3}$ and any $n\geq2$, this implies $r_{\rm crit}\gg r_{\rm s}$. Scattering therefore occurs well outside the event horizon.

Our treatment further assumes that the gravitational fields of a compact DM object and the target nucleus are well approximated by their spherically symmetric monopole contributions at the relevant scattering distances. For an extended horizonless object and for the nucleus, finite-size and nonspherical corrections are of order $\mathcal{O}\!\left(R_{\chi}^2/r_{\rm crit}^2\right)$ and $\mathcal{O}\!\left(R_{N}^2/r_{\rm crit}^2\right)$, respectively, and are suppressed when 
\begin{equation}
    R_\chi^2,\;R_N^2 \ll r_{\rm crit}^2\, ,
    \label{eq:finite_size_condition}
\end{equation}
where $R_N$ denotes the nuclear radius. For a nonrotating black hole, spherical symmetry is exact. If the black hole is rotating, we additionally require its characteristic spin length scales $a_i$ to satisfy $a_i\ll r_{\rm crit}$, so that spin-induced departures from spherical symmetry are negligible over the scattering region.

Finally, the critical orbit must lie within the domain in which the classical higher-dimensional gravitational potential is applicable. This requires
\begin{equation}
    M_D^{-1},\;\delta_{\rm br},\;\delta_\chi\ll r_{\rm crit}\ll R_n\, ,
    \label{eq:ADD_validity}
\end{equation}
where $\delta_{\rm br}$ is the thickness of the Standard Model brane and $\delta_\chi$ characterizes the transverse displacement or localization width of the compact DM object relative to the brane. In our formalism, we assume that the compact DM objects are localized on the Standard Model brane, or remain sufficiently close to it such that $\delta_\chi \ll r_{\rm crit}$. The lower hierarchy also ensures that the encounter occurs well above the fundamental quantum-gravity length $M_D^{-1}$ and that corrections associated with the finite brane thickness are negligible. In the minimal ADD picture, where the brane thickness is expected to be of order the inverse fundamental scale, this latter condition is already implied by $M_D^{-1}\ll r_{\rm crit}$. The upper hierarchy ensures that the extra dimensions are resolved and the short-distance ADD potential applies. Together with \eqref{eq:classical_mass_threshold_general} and \eqref{eq:finite_size_condition}, these conditions define the regime in which the strong-scattering calculation is simultaneously classical, insensitive to the microscopic structure of the compact DM object, and governed by the higher-dimensional ADD gravitational field.

\section*{Experimental Signatures and Projected Sensitivities}

We now turn to the experimental signatures of ADD strong gravitational scattering. The XENON1T and LUX--ZEPLIN (LZ) experiments have performed dedicated searches for ultraheavy DM particles ($10^{12}\,{\rm GeV} < m_\chi < 10^{17}\,{\rm GeV}$) that undergo multiple scattering while traversing a liquid-xenon time-projection chamber, producing spatially aligned and temporally correlated energy deposits \cite{XENON:2023iku,LZ:2024psa}. For the large number of scatters per DM transit relevant to our scenario, XENON1T provides the more appropriate benchmark, since the LZ analysis loses sensitivity as the number of scatters increases, while the XENON1T search remains sensitive to this regime. Thus, our objective is to determine whether classical ADD gravitational scattering produces signals in the multiscatter regime to which XENON1T is sensitive.

Additionally, paleodetectors are a proposed experimental technique for direct detection of DM via the readout of DM-induced nuclear recoil tracks in natural minerals \cite{Baum:2018tfw, Drukier:2018pdy, Edwards:2018hcf, Baum:2021jak}. Previous studies have projected both their sensitivity to weakly interacting massive particle (WIMP)--nucleus interactions and their potential to reconstruct the underlying DM mass and interaction properties~\cite{Theodosopoulos:2026ehn, Theodosopoulos:2026eym}. These projections suggest that paleodetectors can complement conventional direct-detection experiments and probe regions of DM parameter space that may otherwise be difficult to access. ADD strong gravitational scattering naturally produces nuclear recoils in an energy range relevant to WIMP searches. For common target nuclei of paleodetectors, $m_N\sim40~\mathrm{GeV}$, and Galactic velocities $v\sim10^{-3}$, \eqref{eq:ERmax} gives $E_R^{\rm max}\sim80~\mathrm{keV}$, comparable to the recoil energies typically considered in WIMP searches. In this section, we therefore also project the sensitivity of paleodetectors to ADD-mediated strong gravitational scattering. We consider three minerals commonly used in the paleodetector literature, namely gypsum, olivine, and halite \cite{Baum:2024eyr,Hirose:2025jht,Elykov:2026ojl,Calabrese-Day:2026soq,Theodosopoulos:2026kgy,Hedges:2026pgf}. For the numerical results below, we specialize to $n = 2$ large extra dimensions and denote the corresponding fundamental gravitational scale by $M_6$.

The LZ Collaboration recently reported an event consistent with an elastic xenon nuclear recoil of $248\pm23\,\mathrm{(stat)}\pm23\,\mathrm{(sys)}\,\mathrm{keV}$ in its single-scatter search~\cite{LZ:2026axp}. The expected background in this region is low, and the collaboration did not identify a likely background explanation. Several DM interpretations have been proposed~\cite{Freese:2026sga,Freese:2026mfi,Yin:2026jnn,Fan:2026kxx,Wu:2026nhi,Yamashita:2026ump,Unwin:2026rdp}, including Higgsino DM with masses ranging from a few $\mathrm{TeV}$ to hundreds of $\mathrm{TeV}$ or higher~\cite{Freese:2026mfi,Langhoff:2026ujr}. An interpretation involving electromagnetic scattering of a fractionally charged gravitino with a mass near the Planck scale has also been proposed~\cite{Meissner:2026ooy}. For $m_\chi\gg m_{\rm Xe}$ and the recoil energy reported by LZ, \eqref{eq:ERmax} gives a minimum DM incident speed of approximately $300\,\mathrm{km\,s^{-1}}$, well within the Standard Halo Model speed distribution. For the ultraheavy DM considered here, obtaining around one recoil above threshold in xenon-based experiments would require values of the six-dimensional gravitational scale $M_6$ for which the point-nucleus approximation breaks down (see Fig.~\ref{fig:Multiplicity_contour}). Assessing an ADD interpretation in this regime would require accounting for the finite size of the xenon nucleus and using a partial-wave treatment where the classical approximation breaks down. We leave this analysis to future work.

Before presenting the experimental prospects and sensitivity projections, we first show that successive ADD gravitational DM--nucleus scatterings can be treated as independent encounters. We then introduce the differential recoil rate and recoil multiplicity used in the analyses below and identify the region of parameter space in which the classical strong-scattering formalism developed in the previous section is valid. 

A characteristic timescale for a strong encounter is set by the motion near the critical orbit. Using \eqref{eq:bcrit}, \eqref{eq:rcrit} and \eqref{eq:weak_field_critical}, the period of the unstable circular orbit is
\begin{equation}
    T_{\rm crit}
        =
            \frac{2\pi r_{\rm crit}}{v_\phi}
        =
            \frac{2\pi b_{\rm crit}}{v}
            \frac{n-1}{n+1}\, .
            \label{eq:critical_orbit_period}
\end{equation}
By comparison, the time required for the DM object to traverse a typical internuclear separation $d_{\rm nuc}\sim n_{\rm nuc}^{-1/3}$ is $t_{\rm nuc}\sim d_{\rm nuc}/v$, where $n_{\rm nuc}$ is the nuclear number density of the target. For the detectors considered here, $d_{\rm nuc}$ is typically a few angstroms. For representative parameters $v\sim10^{-3}$, $m_\chi\sim10^{19}~\mathrm{GeV}$, and $M_6\sim10~\mathrm{TeV}$, we find $r_{\mathrm{crit}}\sim100\,\mathrm{fm}$ and $T_{\rm crit}/t_{\rm nuc}\sim10^{-3}$. An individual strong encounter is therefore completed on a timescale much shorter than that required for the DM object to traverse a typical internuclear separation, justifying the treatment of successive nuclear scatterings as independent encounters. Trajectories very close to $b_{\rm crit}$ can execute multiple windings and consequently have longer dwell times, but they occupy a narrow range of impact parameters and do not appreciably affect the integrated scattering rate.

Consider a detector with an energy threshold $E_{\mathrm{th}}$ containing multiple target nuclear species $N$, with each species contributing a mass fraction $\xi_N$ of the target. If the compact ultraheavy objects constitute a fraction $f_\chi$ of the local DM density $\rho_{\rm DM}$, their local density is $\rho_\chi=f_\chi\rho_{\rm DM}$. The differential recoil rate per unit target mass, integration time, and recoil energy is then
\begin{equation}
    \frac{{\rm d}R}{{\rm d}E_R}
            =
            \frac{\rho_\chi}{m_\chi}
            \sum_N\frac{\xi_N}{m_N}
            \int_{v\geq v_{\min}} {\rm d}^3v\,
            f_{\rm lab}(\mathbf v)\,
            v\,
            \frac{{\rm d}\sigma_N}{{\rm d}E_R}(E_R,v)\, ,
            \label{eq:recoil_rate}
\end{equation}
where $f_{\rm lab}(\mathbf v)$ is the normalized DM velocity distribution in the laboratory frame and $v_{\min}=\sqrt{m_NE_R/(2\mu_N^2)}$ is the minimum DM speed required to produce a recoil of energy $E_R$. We adopt the halo conventions of Ref.~\cite{Baxter:2021pqo} when averaging over the laboratory-frame velocity distribution.

Because the fractional momentum and energy lost by an ultraheavy DM object in an individual nuclear recoil are negligible, its trajectory through the detector remains approximately straight and a single transit can generate multiple recoils. For a homogeneous detector, we define the velocity-averaged linear recoil multiplicity as the mean number of above-threshold nuclear recoils per unit DM path length, following the convention of Ref.~\cite{XENON:2023iku},
\begin{equation}
    \lambda
        =
            \sum_N n_N
            \int {\rm d}^3v\,
            f_{\rm lab}(\mathbf v)\,
            \sigma_N(v;E_{\rm th})\, ,
            \label{eq:linear_multiplicity}
\end{equation}
where $n_N$ is the number density of nuclear species $N$. \eqref{eq:recoil_rate} and \eqref{eq:linear_multiplicity} connect the microscopic strong gravitational cross section to the scattering observables relevant for both conventional direct-detection experiments and paleodetectors.

\begin{figure}
    \centering
    \includegraphics[width=\linewidth]{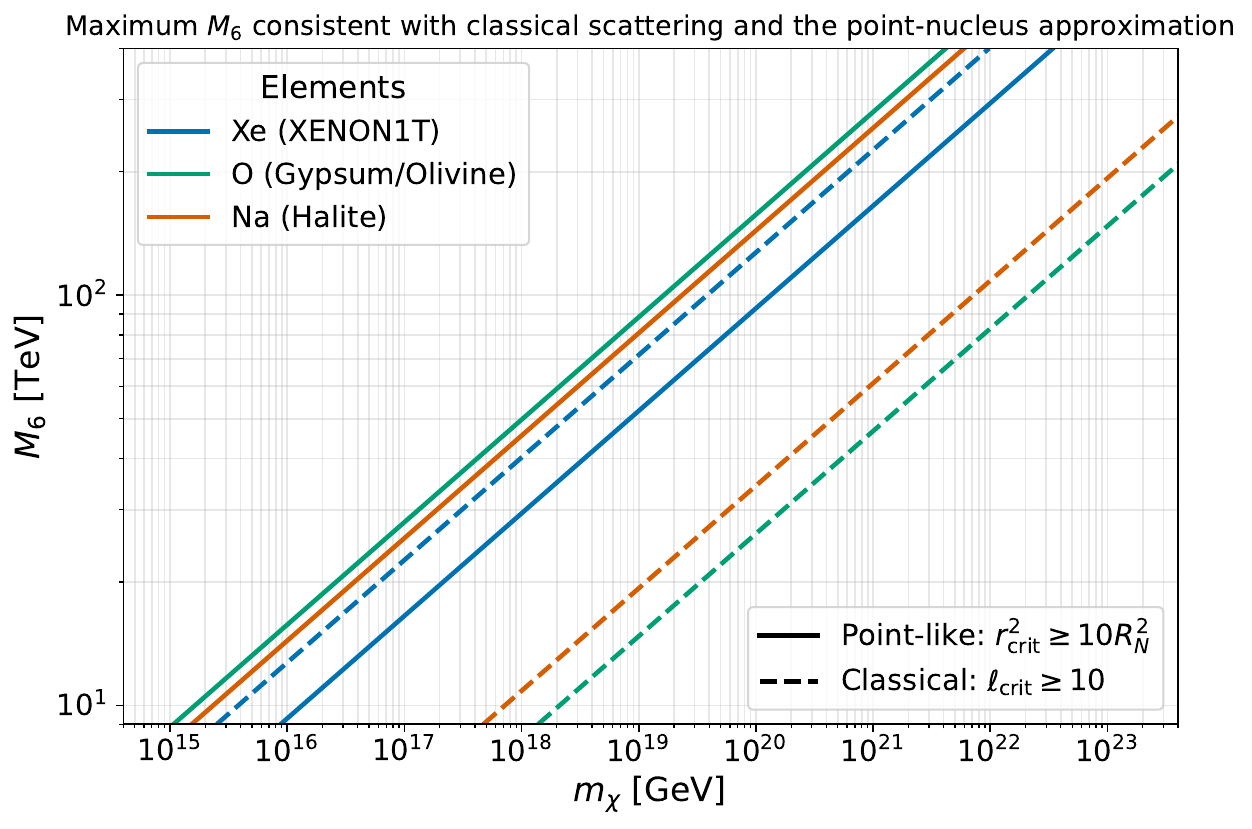}
    \caption{Maximum six-dimensional gravitational scale $M_6$ consistent with the classical-scattering condition (dashed lines, $\ell_{\mathrm{crit}}\geq10$) and the point-nucleus approximation (solid lines, $r_{\mathrm{crit}}^2\geq10R_N^2$), shown as a function of the DM mass $m_\chi$, for $v=220\,\mathrm{km}\;\mathrm{s}^{-1}$. For XENON1T, the relevant validity boundary is set by the point-nucleus condition for Xe, whereas for paleodetectors it is set by the classicality condition for the lightest target nucleus in each mineral: O for gypsum and olivine, and Na for halite. The point-nucleus condition becomes increasingly restrictive for heavy nuclei such as Xe, while the classicality requirement is more restrictive for lighter nuclei, as encountered in natural minerals. 
    }
    \label{fig:validity_region}
\end{figure}

Before evaluating the experimental signals, we restrict the parameter space to the regime in which all conditions required for the validity of the classical strong-scattering formalism are simultaneously satisfied. For the representative parameters considered above, $r_{\rm crit}\sim\mathcal{O}(10^2)~\mathrm{fm}$, while for $M_6\sim10~\mathrm{TeV}$ the fundamental gravitational length is $M_6^{-1}\sim2\times10^{-5}~\mathrm{fm}$, and the compactification radius $R_2$ is of order micrometers. Thus, the hierarchy in \eqref{eq:ADD_validity} is comfortably satisfied. The condition $R_\chi^2\ll r_{\rm crit}^2$ constrains the class of horizonless compact DM models to which our treatment applies. The classical-scattering condition in \eqref{eq:classical_mass_threshold_general} and the point-nucleus condition $R_N^2\ll r_{\rm crit}^2$ impose restrictions directly on the $(m_\chi, M_6)$ parameter space. These restrictions are shown in Figure~\ref{fig:validity_region}, and only the region in which both conditions are satisfied is used in the experimental analysis below. Specifically, Figure~\ref{fig:validity_region} shows the maximum six-dimensional gravitational scale $M_6$ consistent with the benchmark conditions $\ell_{\rm crit}\geq10$ and $r_{\rm crit}^{2}\geq10R_N^{2}$ as a function of the DM mass $m_\chi$ for representative target nuclei in the liquid-xenon and paleodetector experiments considered here. The two requirements exhibit opposite dependence on target-nucleus mass: the classicality bound scales as $m_{\chi,\rm min}\propto m_N^{-3}M_6^4$ and is therefore most restrictive for light target nuclei, whereas the point-nucleus bound scales as $m_{\chi,\rm min}\propto R_N^3M_6^4\propto A_N M_6^4$, where $A_N$ denotes the mass number of the target nucleus, and becomes more restrictive for heavy target nuclei. Consequently, the relevant validity boundary for XENON1T is set by the point-nucleus condition for Xe, whereas for the paleodetectors it is set by the classicality condition for the lightest nuclei in their composition, O for gypsum and olivine and Na for halite.

We estimate the maximum DM-mass reach of the experiments considered here, set by the requirement that a sufficient number of DM objects traverse the target during its exposure. Therefore, at sufficiently large $m_\chi$, the decreasing DM number flux, which scales as $1/m_\chi$, ultimately limits the mass reach.  
As noted by the XENON1T multiscatter search~\cite{XENON:2023iku}, the larger exposures of XENONnT and LZ may extend the DM-mass reach of such multiscatter searches to $\sim 10^{18}\,\mathrm{GeV}$,  approximately one order of magnitude higher than in XENON1T, while future experiments such as DarkSide-20k~\cite{DarkSide-20k:2017zyg} and DARWIN/XLZD~\cite{DARWIN:2016hyl,Aalbers:2022dzr} may extend the reach beyond the Planck mass ($\sim10^{19}\,\mathrm{GeV}$). For paleodetectors, the geological exposure time allows sensitivity to substantially smaller DM fluxes. The expected number of DM objects traversing a sample during an exposure time $T$ is
\begin{equation}
    N_\chi^{\rm trav}
        =
            \frac{f_\chi\rho_{\rm DM}T}{m_\chi}
            \int {\rm d}^3v\;f_{\rm lab}(\mathbf v)\;
            v\,A_\perp(\hat{\mathbf v})
            \, ,
            \label{eq:paleo_transits}
\end{equation}
where $A_\perp(\hat{\mathbf v})$ is the sample area projected perpendicular to the incident direction. For an approximately isotropic flux through a cubic sample of mass $M$ and density $\rho_{\rm det}$, the mean projected area is $\langle A_\perp\rangle=3(M/\rho_{\rm det})^{2/3}/2$. We conservatively require at least $N_{\rm min}$ DM objects to traverse the sample, where $N_{\rm min}$ denotes the minimum number of DM particles crossing the detector required for inclusion in our sensitivity analysis. The corresponding maximum DM mass is
\begin{equation}
\begin{aligned}
    m_\chi^{\rm max}
        \simeq\;&
            3.9\times10^{23}~{\rm GeV}\,
            f_\chi
            \left(\frac{10}{N_{\rm min}}\right)
            \left(\frac{\rho_{\rm DM}}{0.3~{\rm GeV\,cm^{-3}}}\right)
            \\[1mm]
    &
            \times
            \left(\frac{T}{1~{\rm Gyr}}\right)
            \left(\frac{M}{100~{\rm g}}\right)^{2/3}
            \left(\frac{2.32~{\rm g\,cm^{-3}}}{\rho_{\rm det}}\right)^{2/3},
\end{aligned}
\label{eq:paleo_mass_reach}
\end{equation}
where $\rho_{\mathrm{gyp}}=2.32\,\mathrm{g}\;\mathrm{cm}^{-3}$ is the mass density of the mineral gypsum, which is a common target mineral used in paleodetector literature. For the paleodetector projections presented below, we adopt the conservative benchmark $N_{\rm min}=10$ and restrict the displayed DM-mass range accordingly.

The ADD framework does not by itself specify the particle or compact-object nature of DM. In contrast, in Universal Extra Dimension models \cite{Appelquist:2000nn}, where Standard Model fields propagate in the extra dimensions, a conserved KK parity can render the lightest KK excitation stable and provide a DM candidate~\cite{Servant:2002aq, Servant:2002hb}. In the minimal ADD construction considered here, Standard Model fields are localized on the brane and this mechanism for stabilizing a Standard Model KK excitation is absent. We therefore treat the origin and cosmological production of the compact ultraheavy DM objects independently of the ADD gravitational sector and, for the experimental signatures and sensitivity projections below, assume that they constitute all of the local DM, $f_\chi = 1$. For a subdominant abundance, the DM flux and predicted event rates scale linearly with $f_\chi$.

The observable contribution from trajectories with $b<b_{\rm crit}$ depends on the microscopic nature of the compact DM object and cannot be determined from its exterior gravitational field alone. We therefore consider a model-independent benchmark including only exterior trajectories with $b>b_{\rm crit}$. In this case, the recoil spectrum and the above-threshold cross section are completely determined by the ADD potential. Trajectories with $b<b_{\rm crit}$ are conservatively assumed to produce no observable signal.

To illustrate the largest possible effect of the model-dependent region $b<b_{\rm crit}$ for a horizonless object, we also explore, in the SI Appendix, an optimistic scenario in which every subcritical encounter produces one above-threshold recoil.


\subsection*{XENON1T}
The XENON1T collaboration performed a dedicated search for ultraheavy, multiply interacting massive particles (MIMPs), targeting the characteristic multiscatter signals produced by spin-independent (SI) and spin-dependent (SD) DM--nucleus interactions \cite{XENON:2023iku}. To determine how efficiently such signals would be identified, the collaboration simulated MIMP transits through the detector and the resulting detector response. The interaction-dependent quantities entering these simulations are the per-meter nuclear-recoil multiplicity, $\lambda$, defined as the mean number of above-threshold nuclear recoils per unit DM path length, and the differential cross section, $d\sigma/dE_R$, which determines their recoil-energy distribution. The simulations are then used to calculate the signal acceptance, defined as the fraction of simulated MIMP events that satisfy the experimental selection criteria. The acceptance is systematically smaller for SD than for SI scattering because SD interactions produce a larger relative fraction of high-energy recoils, $E_R\gtrsim70\,\mathrm{keV}$, which enhance fluctuations and peak splitting in the merged scintillation signal and thereby reduce its reconstruction efficiency. The SD neutron-only and proton-only acceptances also differ because their distinct xenon nuclear spin structure functions produce different recoil-energy distributions and, consequently, different fractions of high-energy recoils. For all the interactions considered in XENON1T, the highest acceptance is achieved for $\lambda\sim\mathcal{O}(10^2)~{\rm m}^{-1}$.

\begin{figure}
    \centering
    \includegraphics[width=\columnwidth]
    {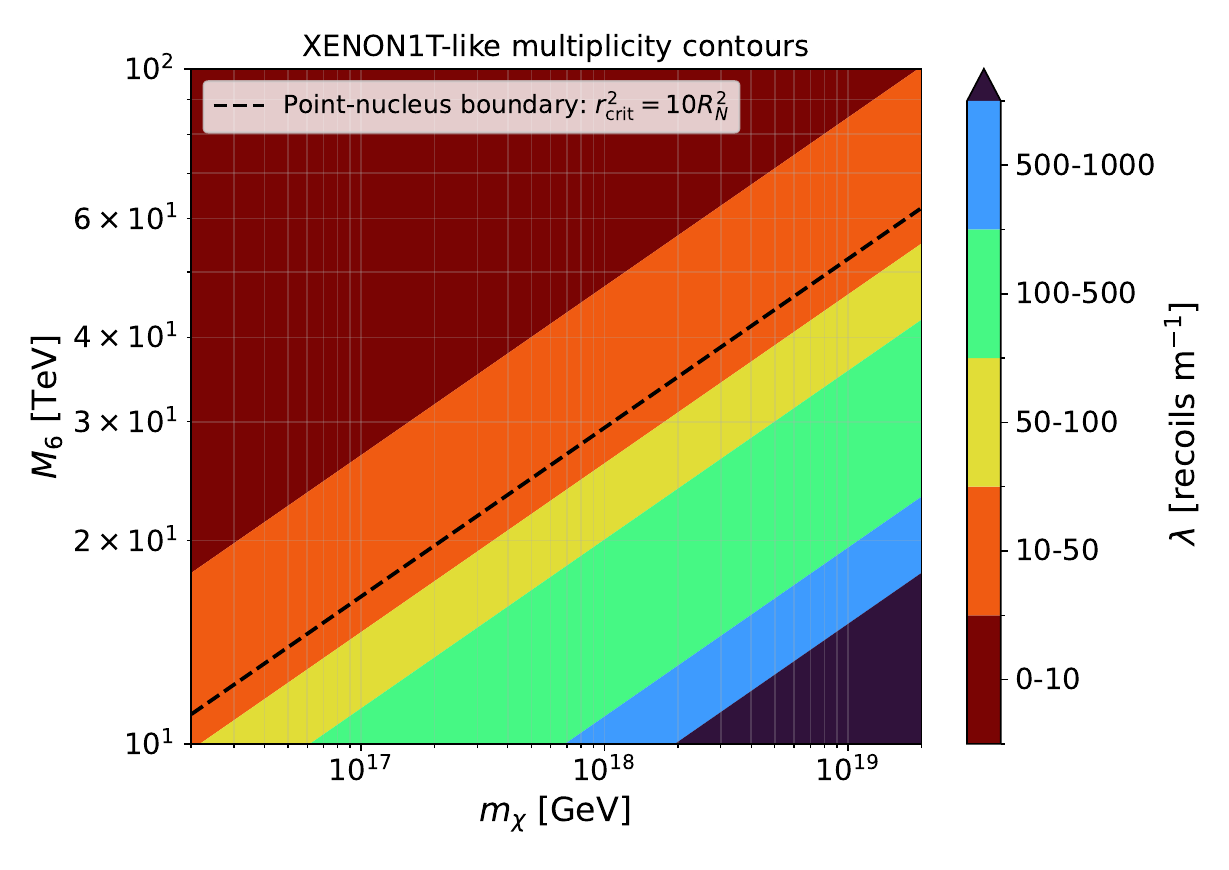}
    \caption{For the case of $n = 2$ extra dimensions, velocity-averaged per-meter recoil multiplicity $\lambda$ for ADD gravitational scattering in a XENON1T-like liquid-xenon target, shown in the $(m_\chi,M_6)$ plane. Colored regions denote different ranges of $\lambda$. Only exterior trajectories with $b>b_{\rm crit}$ are included. The calculation assumes the Standard Halo Model velocity distribution \cite{Baxter:2021pqo} and an effective threshold $E_{\rm th}=4.9~{\rm keV}$ motivated by the lower edge of the XENON1T single-scatter WIMP search region \cite{XENON:2018voc}. The dashed black line marks the boundary of the point-nucleus approximation, $r_{\rm crit}^2=10R_N^2$, with our framework valid below the line. Within this regime, ADD gravitational scattering yields multiplicities $\lambda\sim\mathcal{O}(10^2)~{\rm m}^{-1}$, corresponding to the region of highest XENON1T signal acceptance, for a variety of values of $(m_\chi,M_6)$ as shown.
    }
    \label{fig:Multiplicity_contour}
\end{figure}

We need to determine whether ADD gravitational scattering (for the case of $n = 2$ extra dimensions) produces signals in the region where the XENON1T multiscatter search has its highest acceptance. This requires two conditions. First, the characteristic recoil multiplicity should reach $\lambda\sim\mathcal{O}(10^2)~{\rm m}^{-1}$ within the regime of validity of our calculation.  
To test the first condition, in Figure~\ref{fig:Multiplicity_contour} we show the velocity-averaged per-meter recoil multiplicity $\lambda$ in the $(m_\chi,M_6)$ plane, including only the model-independent exterior trajectories with $b>b_{\rm crit}$. The point-nucleus boundary is shown by the dashed black line. A substantial region below this boundary yields $\lambda\sim\mathcal{O}(10^2)~{\rm m}^{-1}$, demonstrating that the multiplicities for which XENON1T achieves its highest acceptance are realized within the regime of validity of our framework.

For the second condition, we need to ensure that the ADD recoil spectrum does not contain too large a fraction of high-energy recoils with $E_R\gtrsim70~{\rm keV}$, because these have been found to have poor signal acceptance in XENON1T, due to fluctuations and peak splitting of the merged scintillation pulse. Since we cannot directly propagate our predicted ADD recoils through a simulated XENON detector, we instead use the existing studies of SI and SD multiple-scattering events as proxies for the ADD signal. To justify this procedure, we verify that the fraction of high-energy ADD recoils does not exceed that of the benchmark interaction used for comparison. As shown below, the SD-proton interaction provides the most conservative benchmark.

We compare the recoil-energy distributions of ADD gravitational scattering with those of the SI, SD neutron-only, and SD proton-only interactions considered by XENON1T. For an incoming DM particle with fixed velocity $v=220~{\rm km\,s^{-1}}$, we define the fraction of its above-threshold recoils with energies exceeding $70~{\rm keV}$ (the fraction of recoils with poor signal acceptance in XENON1T) as
\begin{equation}
    P_{>70}(v)
        \equiv
            \frac{
            \displaystyle \int_{70\,{\rm keV}\vphantom{1_{1_{1}}}}^{E_R^{\max}(v)}
            {\rm d}E_R\,\frac{{\rm d}\sigma}{{\rm d}E_R}(E_R,v)
            }{
            \displaystyle \int_{E_{\rm th}}^{E_R^{\max}(v)\vphantom{1^{1^{1}}}}
            {\rm d}E_R\,\frac{{\rm d}\sigma}{{\rm d}E_R}(E_R,v)
            }\, ,
\end{equation}
where $E_R^{\max}(v)=2\mu_N^2v^2/m_N$ is the maximum kinematically allowed recoil energy. We calculate the differential cross sections for the SI, SD neutron-only, and SD proton-only interactions following the conventions adopted by XENON1T \cite{XENON:2023iku}, with the spin-dependent structure functions defined as in \cite{XENON:2019rxp} and evaluated using the xenon nuclear-structure calculations of Klos {\it et al.} \cite{Klos:2013rwa}.  At $v=220~{\rm km\,s^{-1}}$ and $E_{\mathrm{th}}=4.9\,\mathrm{keV}$, we find $P_{>70}^{\rm SI}=0.8\%$, $P_{>70}^{\text{SD-n}}=14.3\%$, $P_{>70}^{\text{SD-p}}=24.5\%$, and $P_{>70}^{\rm ADD}=10.6\%$. In particular, $P_{>70}^{\rm ADD}$ is smaller than the corresponding fractions for both SD interactions. 
These results suggest that, at fixed $\lambda$, an ADD signal would have a higher acceptance than the SD benchmarks. We will adopt the SD-proton interaction, which provides the weaker of the two SD sensitivities, as a conservative proxy for the ADD signal.

We adopt $E_{\rm th}=4.9~{\rm keV}$ as an effective nuclear-recoil threshold, corresponding to the lower edge of the region of interest used in the XENON1T single-scatter WIMP search \cite{XENON:2018voc}. This threshold was not used as a hard recoil-energy cut in the dedicated MIMP analysis and therefore provides only an approximate treatment of the detector response in our recast. A dedicated propagation of the ADD recoil distribution through the XENON1T detector simulation would be required to determine the acceptance quantitatively; nevertheless, the existing SD acceptance provides a conservative benchmark for estimating the XENON1T sensitivity to ADD gravitational scattering.

\begin{figure}
    \centering
    \includegraphics[width=\columnwidth]
    {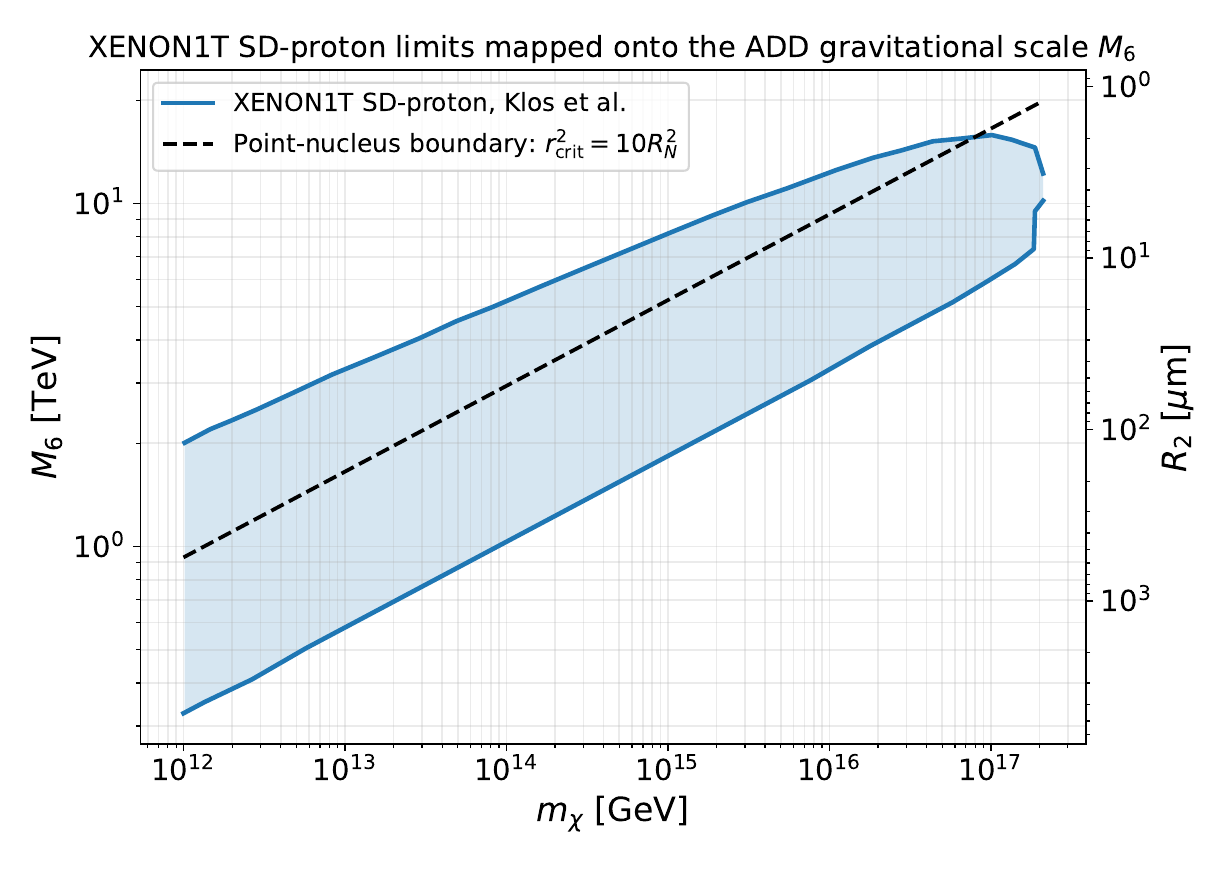}
    \caption{For the case of $n = 2$ extra dimensions, indicative XENON1T sensitivity to the ADD gravitational scale $M_6$, obtained by matching the per-meter recoil multiplicity of ADD scattering to that corresponding to the 90\% confidence-level SD-proton cross-section contour reported by XENON1T \cite{XENON:2023iku}, using the xenon nuclear-structure calculations of Klos {\it et al.} \cite{Klos:2013rwa}. The upper blue curve is obtained from the lower-cross-section edge of the XENON1T exclusion contour and provides our conservative estimate of the XENON1T reach in $M_6$. The lower blue curve corresponds to the maximum cross section simulated in the XENON1T analysis, which is limited by the computational cost of modeling the very large number of scatters produced by a transiting MIMP, and should therefore not be interpreted as a physical loss of sensitivity at smaller $M_6$. The dashed black line denotes the boundary of the point-nucleus approximation, $r_{\rm crit}^2=10R_N^2$; the framework is valid below this line. The right vertical axis shows the corresponding compactification radius $R_2$ inferred from the relation between $M_6$ and $R_2$ in \eqref{eq:Planck_relation}.}
    \label{fig:XENON1T_M6_limit}
\end{figure}

We now use the XENON1T multiscatter search to obtain an indicative sensitivity to ADD strong gravitational scattering. 
For DM masses between $10^{12}$ and $2\times10^{17}~{\rm GeV}$, we calculate the per-meter recoil multiplicity corresponding to the 90\% confidence-level SD-proton cross-section contour reported by XENON1T \cite{XENON:2023iku}, using the xenon nuclear-structure calculations of Klos {\it et al.} \cite{Klos:2013rwa}. For each DM mass, we then determine the value of $M_6$ for which ADD gravitational scattering produces the same multiplicity. Figure~\ref{fig:XENON1T_M6_limit} shows our results in the ($M_6, m_\chi$) plane.
The  upper $M_6$ curve, obtained from the lower-cross-section edge of the XENON1T exclusion contour, provides our indicative conservative estimate of the XENON1T reach in $M_6$. The lower $M_6$ curve corresponds instead to the maximum cross section considered in the XENON1T analysis, which is set by the computational difficulty of simulating the very large number of interactions produced by a transiting MIMP \cite{XENON:2023iku}, and should therefore not be interpreted as a physical loss of sensitivity at smaller $M_6$. The right vertical axis gives the compactification radius $R_2$ corresponding to each value of $M_6$ through \eqref{eq:Planck_relation}, providing a direct translation of the gravitational-scale reach into the associated size of the two extra dimensions. The dashed black line shows the boundary of the point-nucleus condition, with the region below the line satisfying this requirement. We emphasize that this procedure is not a detector-level recast of the XENON1T data. A robust exclusion on $M_6$ would require propagating the ADD recoil spectrum through the full XENON1T detector-response, reconstruction, and event-selection simulation.

At $m_\chi\sim10^{17}\,\mathrm{GeV}$, the indicative XENON1T reach extends to $M_6 \sim 15\,\mathrm{TeV}$, comparable to the current collider bounds on the six-dimensional gravitational scale~\cite{ParticleDataGroup:2024cfk, ATLAS:2021kxv}. Through \eqref{eq:Planck_relation}, this value corresponds to a compactification radius $R_2\sim2\ \mu\mathrm{m}$. For $m_\chi\lesssim10^{17}\,\mathrm{GeV}$, however, the point-nucleus condition becomes more restrictive than the indicative experimental sensitivity, and therefore sets the upper range of $M_6$ for which the present calculation can be applied reliably. This boundary should not be interpreted as a loss of experimental sensitivity: extending the prediction into this region requires accounting for the finite spatial extent of the xenon nucleus and calculating the gravitational scattering from its extended nuclear mass distribution rather than treating the nucleus as a point source.

Direct gravitational scattering from electrons does not provide an additional observable signal in liquid xenon. Independently of the interaction strength, elastic two-body kinematics limits the maximum energy transferred to an electron initially at rest to $E_{e,\max}=2\mu_{\chi e}^2v^2/m_e\simeq2m_ev^2$ for $m_\chi\gg m_e$. This corresponds to $E_{e,\max}\simeq0.55~{\rm eV}$ at $v=220~{\rm km/s}$ and remains below approximately $8~{\rm eV}$ even for the largest DM velocities in the Standard Halo Model \cite{Baxter:2021pqo}. Since these energies lie below the $\simeq9.28~{\rm eV}$ band gap of liquid xenon~\cite{Aprile:2009dv}, direct DM--electron scattering cannot produce ionization or scintillation quanta and can therefore be neglected in the XENON1T signal considered here.

\subsection*{\boldmath Paleodetectors for the case of $n = 2$ extra dimensions}
Paleodetectors are ancient natural minerals that have passively recorded damage produced by nuclear recoils over geological timescales, potentially as long as ${\cal O}(1)\;\mathrm{Gyr}$ \cite{Baum:2018tfw, Drukier:2018pdy, Edwards:2018hcf, Baum:2021jak}. Rather than obtaining a large exposure by instrumenting an increasingly massive detector, as in conventional direct-detection experiments, paleodetectors exploit their exceptionally long integration time. After extraction, the permanent damage features can in principle be read out with nanometer-scale microscopy \cite{Calabrese-Day:2026soq,Hedges:2026pgf}. We consider gypsum ($\mathrm{CaSO_{4}}\cdot 2\mathrm{H_{2}O}$), halite ($\mathrm{NaCl}$), and olivine ($\mathrm{Mg}_{1.6}\mathrm{Fe}^{2+}_{0.4}\mathrm{SiO}_{4}$) as representative target minerals.

The relation between recoil energy and track length $x_T$ is determined by the stopping power in the target mineral. Expressed in terms of $x_T$, the differential event rate reads
\begin{equation}
    \frac{{\rm d} R}{{\rm d}x_T}
        =
            \sum_{N} \xi_{N}
            \left(\frac{{\rm d}R}{{\rm d}E_R}\right)_{\!N}
            \left(\frac{{\rm d}E_R}{{\rm d}x_T}\right)_{\!N} ,
            \label{eq:dRdx}
\end{equation}
where $({\rm d}R/{\rm d}E_R)_{N}$ is given in \eqref{eq:recoil_rate}, and $({\rm d}E_R/{\rm d}x_T)_{N}$ is the stopping-power calculated using \textit{SRIM}~\cite{ZIEGLER20101818}. The experimentally accessible quantity is the binned track-length spectrum. For a sample of mass $M$ and age $t_{\rm age}$, the expected number of tracks in the $i$th track-length bin is
\begin{equation}
    N_i
        =
            M\,t_{\rm age}
            \int {\rm d}x_T'\;
            W_i(x_T';\sigma_x)\;
            {\rm d}R/{\rm d}x_T'
            ,
\end{equation}
where $W_i$ is defined in Ref.~\cite{Theodosopoulos:2026ehn} and accounts for the finite spatial resolution $\sigma_x$ of the readout. The total $N_i$ contains both the ADD gravitational-scattering signal and the expected nuclear-recoil backgrounds.

Since ADD gravitational scattering and WIMP scattering produce nuclear recoils in similar energy ranges, the dominant backgrounds are common to both searches. Thus, the relevant backgrounds arise from neutrinos and  radioactivity in the mineral \cite{Theodosopoulos:2026ehn, Drukier:2018pdy, Baum:2019fqm}. We include estimations and uncertainties for the number of nuclear recoil backgrounds induced by solar, diffuse-supernova, Galactic-supernova, and atmospheric neutrinos calculated as in Ref.~\cite{Theodosopoulos:2026ehn}. Radiogenic neutrons are generated predominantly by spontaneous fission and $(\alpha,n)$ reactions associated with trace radioactive elements, primarily ${}^{238}\mathrm{U}$. Consequently, paleodetector studies focus on minerals found in particularly radiopure geological environments, such as marine evaporite deposits and ultrabasic rocks. Following earlier studies~\cite{Drukier:2018pdy,Baum:2019fqm}, we assume ${}^{238}\mathrm{U}$ mass fractions of $C^{238} = 10^{-11}$ for gypsum and halite and $C^{238} = 10^{-10}$ for olivine. Following previous paleodetector analyses, we calculate the neutron production using SOURCES-4A~\cite{sources4a1999} and compute the resulting recoil spectra with neutron–nucleus cross sections from the TENDL-2017 library~\cite{KONING20122841}, accessed via JANIS 4.0~\cite{SOPPERA2014294}. Hydrogen-containing minerals such as gypsum efficiently moderate these neutrons and therefore exhibit substantially smaller radiogenic-neutron backgrounds. We also retain the isolated ${}^{234}\mathrm{Th}$ recoil background from the first $\alpha$ decay in the ${}^{238}\mathrm{U}$ chain, as in Ref.~\cite{Drukier:2018pdy}. Cosmogenic backgrounds can be strongly suppressed by selecting minerals that remained deeply buried throughout their geological history.

We project the sensitivity using the binned profile-likelihood analysis used in Ref.~\cite{Theodosopoulos:2026ehn}. For each $(m_\chi,M_6)$, the expected track-length spectrum is the sum of the ADD signal and background contributions, and the number of tracks in each bin is treated as Poisson distributed. The sample mass and age, neutrino flux normalizations, and ${}^{238}\mathrm{U}$ concentration are treated as nuisance parameters with Gaussian external constraints, following Ref.~\cite{Theodosopoulos:2026ehn}. To determine the expected exclusion sensitivity, we construct an Asimov data set \cite{Cowan:2010js} containing only the predicted backgrounds and compare it with the signal-plus-background hypothesis through the profile-likelihood-ratio test statistic, $q(M_6;m_\chi)$. Assuming Wilks' theorem \cite{Wilks:1938dza}, we define the projected 90\% confidence-level limit by $q(M_6;m_\chi)=2.71$. Because the ADD interaction strengthens rapidly as $M_6$ decreases, this procedure yields a lower limit on $M_6$: values below the limit predict an excess of damage tracks incompatible with the background-only expectation at 90\% confidence level.

\begin{figure}
    \centering
    \includegraphics[width=\columnwidth]
    {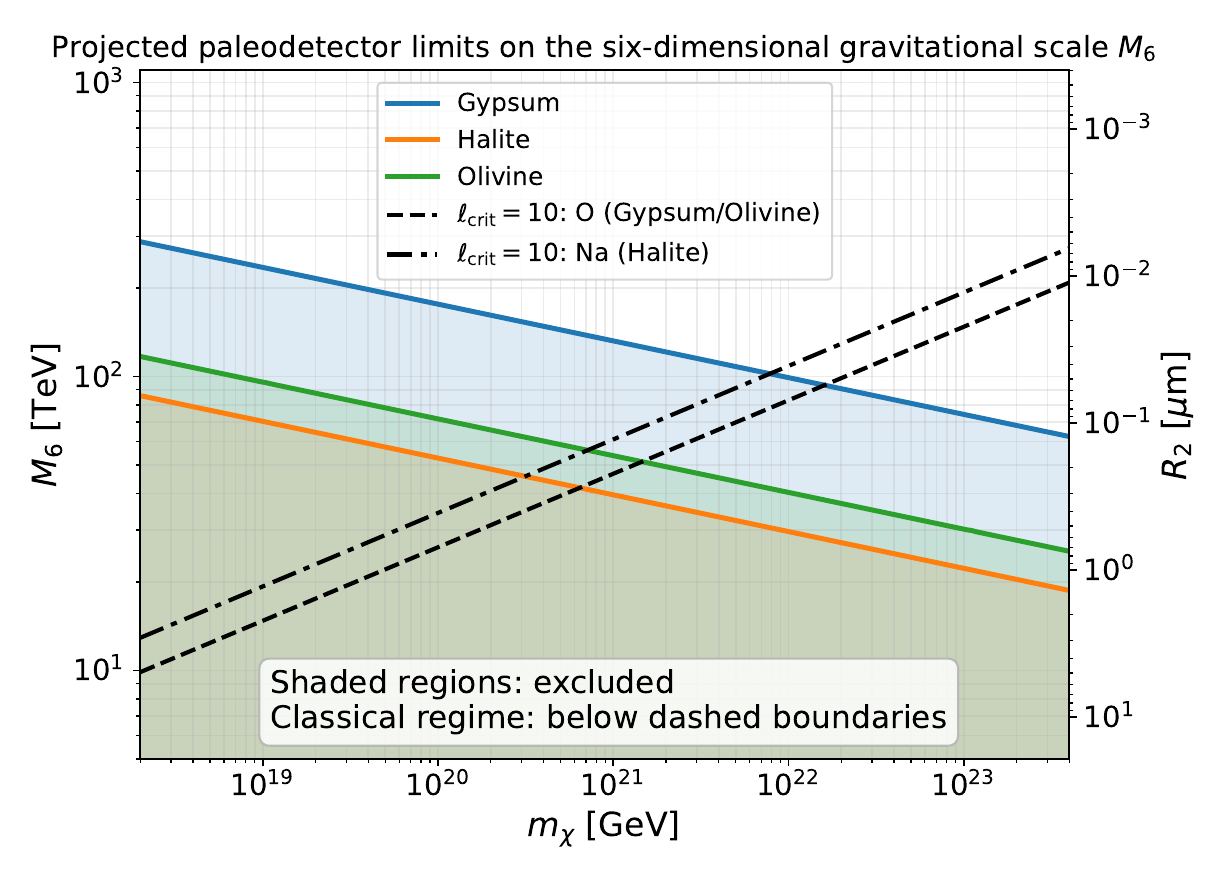}
    \caption{
    For the case of $n = 2$ extra dimensions, projected paleodetector 90\% confidence-level lower limits on $M_6$ as a function of the ultraheavy DM mass $m_\chi$ for gypsum, halite, and olivine. The projections assume a $1\,\mathrm{Gyr}$-old, $100\,\mathrm{g}$ mineral sample with a spatial readout resolution of $15\,\mathrm{nm}$ and include neutrino and radiogenic backgrounds. The projected exclusion limits (solid lines) include only the model-independent exterior-scattering contribution from trajectories with $b>b_{\rm crit}$; the shaded regions below the curves are projected to be excluded. Dashed and dot-dashed lines show the classicality boundary for the angular momentum $\ell_{\rm crit}=10$, evaluated at $v=220\,\mathrm{km\,s^{-1}}$ using $\mathrm{O}$ for gypsum and olivine and $\mathrm{Na}$ for halite; below these lines, the classical-scattering description is quantitatively controlled. The right vertical axis shows the corresponding compactification radius $R_2$ inferred from the relation between $M_6$ and $R_2$ in \eqref{eq:Planck_relation}.}
    \label{fig:paleo_limit}
\end{figure}

Figure~\ref{fig:paleo_limit} shows the projected limits on $M_6$ for gypsum, halite, and olivine, assuming $t_{\rm age}=1\,\mathrm{Gyr}$, $M=100\,\mathrm{g}$, and a spatial resolution $\sigma_x=15\,\mathrm{nm}$. Following previous paleodetector studies~\cite{Theodosopoulos:2026ehn,Theodosopoulos:2026eym}, these parameters define the high-exposure (HE) benchmark scenario. 
The corresponding compactification radius $R_2$, related to $M_6$ through \eqref{eq:Planck_relation}, is shown on the right vertical axis, allowing the projected limits on the fundamental gravitational scale to be directly interpreted as constraints on the size of the two extra dimensions. The shaded regions below the solid lines, in Figure~\ref{fig:paleo_limit}, are excluded. Gypsum provides the strongest nominal sensitivity, followed by olivine and halite, reflecting in particular the suppression of radiogenic neutrons by hydrogen in gypsum and the different assumed radiopurities of the target minerals. The limits gradually weaken toward larger $m_\chi$ because the number flux of ultraheavy DM decreases as $1/m_\chi$, consistent with the approximate scaling $M_6\propto m_\chi^{-1/8}$. We conservatively include only the model-independent exterior trajectories with $b>b_{\rm crit}$; any observable damage produced by subcritical encounters with $b<b_{\rm crit}$ would therefore strengthen the projected sensitivity. The dashed lines show the classicality condition $\ell_{\rm crit}=10$, evaluated using $\mathrm{O}$ for gypsum and olivine and $\mathrm{Na}$ for halite. Only the portions of the projected limits lying below the corresponding dashed lines fall within the classical-scattering regime.

Overall, paleodetectors extend the direct-detection reach to ultraheavy DM masses as large as $m_\chi\simeq4\times10^{23}\,\mathrm{GeV}$, more than six orders of magnitude beyond the $m_\chi\lesssim2\times10^{17}\,\mathrm{GeV}$ range considered in our XENON1T analysis. Within the region in which the classical-scattering calculation is quantitatively controlled, gypsum provides the strongest projected sensitivity: the limit reaches $M_6\simeq90\,\mathrm{TeV}$ at $m_\chi\simeq10^{22}\,\mathrm{GeV}$ and remains at $M_6\simeq70\,\mathrm{TeV}$ near the upper end of the mass range. Through \eqref{eq:Planck_relation}, these scales correspond to compactification radii $R_2\simeq0.05\text{--}0.1\ \mu\mathrm{m}$. For $m_\chi\gtrsim10^{22}\,\mathrm{GeV}$, the strongest projected paleodetector reach extends to fundamental gravitational scales almost an order of magnitude above the $M_6\simeq11.2\,\mathrm{TeV}$ scale currently probed by collider searches~\cite{ParticleDataGroup:2024cfk,ATLAS:2021kxv} and becomes comparable to the corrected astrophysical constraint $M_6\gtrsim90\,\mathrm{TeV}$ from supernova and neutron-star observations~\cite{Hannestad:2003yd}.  
These probes are complementary: collider and astrophysical constraints arise from the production and evolution of Kaluza--Klein gravitons, whereas the sensitivity obtained here directly tests the enhanced gravitational interaction of ultraheavy DM with ordinary matter. The classicality boundaries (dashed lines) are not hard sensitivity cutoffs; beyond them, semiclassical or quantum corrections are required for a quantitatively reliable sensitivity estimate.

\section*{Discussion and Conclusions}
In this work, we developed a general framework for the classical strong gravitational scattering of ultraheavy DM ($m_\chi \sim 10^{12}\text{--}10^{23}\,\mathrm{GeV}$) from nuclei in the Arkani-Hamed--Dimopoulos--Dvali (ADD) scenario with $n\geq2$ flat extra spatial dimensions, considering compact DM objects that may be either finite-size horizonless configurations or black holes. We show that strong ADD gravitational scattering can place ultraheavy DM in the multiply interacting massive particle (MIMP) regime probed by conventional direct-detection experiments \cite{XENON:2023iku} and we derive a conservative estimate of the XENON1T sensitivity to the six-dimensional gravitational scale $M_6$. Finally, we project the sensitivity of paleodetectors to classical ADD gravitational interactions and show that their geological exposures provide access to substantially larger DM masses.

Several conditions must be satisfied in our analysis.
We restrict our analysis to the region of the $(m_\chi,M_D)$ parameter space in which the DM--nucleus motion is classical and the characteristic scattering distance is sufficiently larger than the sizes of the target nucleus and the compact DM object that their gravitational fields can be described by their monopole contributions.
The scattering must also occur outside the surface of a horizonless object or the event horizon of a black hole, and at distances sufficiently larger than the fundamental gravitational and brane-thickness scales that quantum-gravity and brane-structure effects are negligible, while remaining sufficiently smaller than the compactification radius for the higher-dimensional ADD potential to apply.
Together, these requirements define a nontrivial but experimentally relevant region of parameter space.
The finite-size condition is most restrictive for heavy nuclei like xenon, whereas classicality becomes increasingly important for the lighter nuclei relevant to paleodetectors.
Approaching the classicality boundary does not imply that the gravitational interaction disappears, but rather that the purely classical description developed here breaks down and must be replaced by a semiclassical or quantum treatment.

To explore the experimental signatures of strong ADD gravitational scattering, we focused on the case of $n = 2$ extra dimensions.
The multiply interacting
massive particle (MIMP) topology provides a natural signature of this interaction: an ultraheavy DM object loses only a negligible fraction of its energy and momentum in each collision and therefore traverses the target along an approximately straight trajectory while producing multiple correlated nuclear recoils.
We conservatively include only the model-independent exterior-scattering contribution from trajectories with $b>b_{\rm crit}$ (incoming particles scatter back out to infinity), whose dynamics are completely determined by the exterior ADD gravitational field and are independent of the microscopic nature of the DM object.

We used the existing bounds from a XENON1T multiscatter search \cite{XENON:2023iku} to obtain an indicative sensitivity to ADD strong gravitational scattering. The success of this approach relies on two factors.  First, multiplicities $\lambda\sim\mathcal{O}(10^2)~{\rm m}^{-1}$, for which XENON1T achieves its highest signal acceptance, are realized within the regime of validity of our framework. Secondly, ADD scattering produces a smaller fraction of recoils with $E_R>70~{\rm keV}$ than SD interactions considered by XENON1T; such high-energy recoils have been identified as the principal origin of the reduced SD acceptance in XENON1T.  Thus at fixed multiplicity, the ADD acceptance should be no smaller than the SD benchmark acceptances. We therefore adopted the SD-proton interaction, which provides the weaker of the two SD sensitivities, as a conservative proxy for the ADD signal. 
We translated the corresponding XENON1T 90\% confidence-level contour into an indicative reach in the six-dimensional gravitational scale $M_6$, reaching $M_6\sim15\,\mathrm{TeV}$ at $m_\chi\sim10^{17}\,\mathrm{GeV}$, corresponding to a compactification radius $R_2\sim2\ \mu\mathrm{m}$ and comparable to current collider bounds~\cite{ParticleDataGroup:2024cfk, ATLAS:2021kxv}. For $m_\chi\lesssim10^{17}\,\mathrm{GeV}$, the point-nucleus approximation, rather than the experimental sensitivity, limits the reach of the present calculation, and extending the prediction into this region will require incorporating finite-size corrections to the xenon nuclear mass distribution. This result demonstrates that ADD gravitational scattering can produce signals in a regime to which existing xenon multiscatter data are already sensitive. It should not, however, be interpreted as a detector-level exclusion on $M_6$: establishing a robust constraint requires propagating the ADD recoil spectrum through the complete XENON1T detector response, waveform formation, event reconstruction, and selection analysis.

Paleodetectors are a proposed experimental approach that could provide a complementary probe of nuclear recoils sensitive to substantially larger DM masses by replacing the relatively short exposure times of active detectors with the geological integration times of ancient minerals. ADD gravitational scattering is particularly well suited to the analysis techniques previously developed for WIMP paleodetector searches \cite{Theodosopoulos:2026ehn,Theodosopoulos:2026eym}: despite the vastly larger DM masses and different microscopic interaction, the observables are again nuclear-recoil damage tracks with energies in a similar range, and the same classes of neutrino and radiogenic backgrounds must be considered. We project $90\%$ confidence-level lower limits on $M_6$ for $1\ {\rm Gyr}$-old, $100\ {\rm g}$ gypsum, halite, and olivine samples with $15\ {\rm nm}$ spatial resolution. Gypsum provides the strongest nominal sensitivity, followed by olivine and halite, reflecting differences in mineral composition and radiogenic backgrounds. Within the region in which the classical-scattering calculation is quantitatively controlled, the gypsum projected sensitivity reaches $M_6\simeq90$--$100\,\mathrm{TeV}$ at $m_\chi\simeq10^{22}\,\mathrm{GeV}$ and remains at $M_6\simeq70\,\mathrm{TeV}$ near the upper end of the accessible mass range, $m_\chi\simeq4\times10^{23}\,\mathrm{GeV}$. These gravitational scales correspond to compactification radii $R_2\simeq0.05$--$0.1\ \mu\mathrm{m}$. The projected mass reach extends more than six orders of magnitude beyond that considered in our XENON1T analysis and, near $m_\chi\sim10^{22}\,\mathrm{GeV}$, becomes comparable to the corrected astrophysical constraint $M_6\gtrsim90\,\mathrm{TeV}$~\cite{Hannestad:2003yd}. For all three minerals, the projected limits weaken only gradually toward larger $m_\chi$, consistent with the approximate scaling $M_6\propto m_\chi^{-1/8}$ for $n = 2$: the decreasing DM number flux is partially compensated by the increasing gravitational scattering cross section, until the mass reach ultimately becomes limited by the small number of DM objects traversing the sample. For $m_\chi\lesssim10^{22}\,\mathrm{GeV}$ in gypsum and $m_\chi \lesssim 10^{21}\,\mathrm{GeV}$ in halite and olivine, the projected reach is restricted by the classicality requirement, and a semiclassical treatment could extend the quantitatively controlled sensitivity into this region. As in the xenon analysis, these projections include only the model-independent contribution from exterior trajectories with $b>b_{\rm crit}$ and are therefore conservative with respect to possible signals arising from interactions with the surface or interior of the DM object.
Furthermore, only the portions of the projected limits satisfying the classicality condition should be interpreted quantitatively within the present framework.

Overall, our results demonstrate that conventional direct-detection experiments and paleodetectors can provide complementary probes of strong ADD gravity at microscopic distances.
If gravity is enhanced by large extra dimensions, ultraheavy DM can generate observable nuclear recoils and distinctive multiscatter signatures through gravity alone, despite the extreme weakness of four-dimensional gravitational scattering. This opens a qualitatively new route to direct detection of ultraheavy DM based on its gravitational interaction with ordinary matter. 

Several extensions of the present analysis are particularly well motivated.
A first priority is a dedicated detector-level simulation of the ADD recoil spectrum in XENON1T, and eventually in larger-exposure xenon and argon experiments, which would convert the indicative sensitivity obtained here into statistically robust experimental constraints. Extending these experimental projections beyond the $n = 2$ benchmark considered here would further determine how the direct-detection reach evolves with the number of extra dimensions. On the theoretical side, two extensions could enlarge the region of $(m_\chi,M_D)$ parameter space in which quantitative predictions can be made. For the ($n = 2$) benchmarks, a partial-wave treatment, using semiclassical approximations where applicable, would allow us to reassess the nominal paleodetector sensitivity below $m_\chi\sim10^{22}\,\mathrm{GeV}$ for gypsum and $\sim10^{21}\,\mathrm{GeV}$ for halite and olivine. In particular, the extrapolated classical predictions for gypsum suggest sensitivity to $M_6\sim100\text{--}300\,\mathrm{TeV}$ over $m_\chi\sim10^{19}\text{--}10^{22}\,\mathrm{GeV}$, which requires verification with the improved treatment. Incorporating the finite xenon nuclear mass distribution would similarly extend the scattering calculation beyond the point-nucleus boundary, allowing XENON1T's sensitivity at DM masses smaller than $\sim8\times10^{16}\,\mathrm{GeV}$ to be reassessed.

Modeling the finite size of target nuclei and using a partial-wave treatment where the classical approximation breaks down would also lead to additional interesting studies. One could obtain the recoil spectra needed to assess whether strong ADD scattering could account for LZ’s $248\,\mathrm{keV}$ single-scatter candidate~\cite{LZ:2026axp}. In addition, one could estimate the sensitivity of conventional direct-detection experiments and paleodetectors to the five-dimensional gravitational scale $M_5$ in the case of one extra spatial dimension.

Further, explicit models of horizonless ultraheavy DM could be used to determine the outcome of the model-dependent trajectories with $b < b_{\rm crit}$, which may provide additional observable recoils beyond our conservative exterior-only prediction. For paleodetectors, mineral-specific studies of track formation, survival, and multitrack reconstruction would sharpen the sensitivity projections and could provide additional information for identifying the origin of a signal. In particular, building on the interaction-discrimination framework of Ref.~\cite{Theodosopoulos:2026eym}, it would be interesting to determine whether the track-length spectra and spatial correlations produced by ADD gravitational scattering can be distinguished from those expected from conventional WIMP interactions. Together, these developments could substantially enlarge the parameter space over which direct-detection experiments probe ultraheavy DM through enhanced gravitational interactions at microscopic distances far below those accessible to macroscopic gravitational measurements.   

\acknow{D.T.~and K.F.~acknowledge support by the U.S. Department of Energy, Office of Science, Office of High Energy Physics program under Award Number DE-SC-0022021. The work of M.E.~was supported by ANR grant ANR-23-CE31-0024 EUHiggs. K.F.~is grateful for support from the Jeff \& Gail Kodosky Endowed Chair in Physics at The University of Texas at Austin. K.F. acknowledges support from the Swedish Research Council (Contract No. 638-2013-8993).}

\showacknow{} 

\bibsplit[40]

\bibliography{refs}

\clearpage
\begingroup

\makeatletter
\def\@extra@b@citeb{SI}
\def\@extra@binfo{SI}
\immediate\write\@auxout{\string\gdef\string\@extra@binfo{SI}}
\makeatother

\onecolumn
\parshape=0\relax
\setlength{\columnwidth}{\textwidth}
\setlength{\linewidth}{\textwidth}
\setlength{\hsize}{\textwidth}
\normalfont\normalsize

\fancypagestyle{SIstyle}{%
  \fancyhf{}
  \renewcommand{\headrulewidth}{0pt}
  \renewcommand{\footrulewidth}{0pt}
  \fancyfoot[LO,RE]{%
    \sffamily\bfseries\footnotesize D.~P.~Theodosopoulos {\it et al.}}
  \fancyfoot[RO,LE]{%
    \sffamily\bfseries\footnotesize\thepage}
}
\pagestyle{SIstyle}
\thispagestyle{SIstyle}


\vspace*{1cm}

\begingroup
\raggedright

{\Huge\sffamily\bfseries
Supporting Information for\par}

\bigskip

{\LARGE\sffamily\bfseries
Direct detection of ultraheavy dark matter through strong gravitational scattering in large extra dimensions\par}

\bigskip

{\sffamily\bfseries
Dionysios P.~Theodosopoulos, Manuel Ettengruber, Katherine Freese and Florian K{\"u}hnel\par}

\bigskip

{\sffamily
Corresponding author: Dionysios P.~Theodosopoulos\\
E-mail: d.theodosopoulos@utexas.edu\par}

\endgroup

\bigskip

\section*{This PDF file includes:}

\begin{itemize}
  \item Figure S1
  \item Supporting text

\end{itemize}

\vfill
\clearpage


\setcounter{equation}{0}
\setcounter{figure}{0}
\setcounter{table}{0}

\renewcommand{\theequation}{S\arabic{equation}}
\renewcommand{\thefigure}{S\arabic{figure}}
\renewcommand{\thetable}{S\arabic{table}}

\renewcommand{\theHequation}{SI.\arabic{equation}}
\renewcommand{\theHfigure}{SI.\arabic{figure}}
\renewcommand{\theHtable}{SI.\arabic{table}}


\section*{Supporting Information Text}

\subsection*{(A) One large extra dimension}
We study ultraheavy dark matter (DM)--nucleus gravitational scattering in the Arkani-Hamed--Dimopoulos--Dvali (ADD) framework with one flat compact extra spatial dimension. Laboratory tests of gravity constrain the five-dimensional gravitational scale to $M_5 \gtrsim 3\times 10^5\,\mathrm{TeV}$~\cite{Kapner:2006si}. We find below that our formalism, which assumes classical scattering and pointlike nuclei, predicts no observable signals for this scale within the experimental benchmarks and DM mass ranges considered here.

For separations well below $R_1$, the potential and the distance of closest approach are
\begin{equation}
 V_1(r)=-\frac{m_\chi m_N}{3\pi M_5^3r^2},\qquad
 r_{\mathrm{min}}=\sqrt{b^2-b_1^2},\qquad
 b_1^2(v)=\frac{2(m_\chi+m_N)}{3\pi M_5^3v^2},
 \label{eq:si_n1_potential}
\end{equation}
where $\mu_N = m_\chi m_N/(m_\chi+m_N)$ is the reduced mass. For $b>b_1$, the trajectory has a turning point at $r_{\mathrm{min}}$ and returns to infinity. For $b\leq b_1$, there is no positive turning point, and the trajectory reaches the origin in the ideal point-potential description.

Integrating the orbit from the turning point to infinity gives
\begin{equation}
 \phi_\infty^{(1)}(b)=\frac{\pi b}{2\sqrt{b^2-b_1^2}},\qquad
 \Delta_1(b)=\pi\!\left[\left(1-\frac{b_1^2}{b^2}\right)^{-1/2}-1\right],\qquad
 E_R=E_R^{\mathrm{max}}\sin^2\!\left[\frac{\Delta_1(b)}{2}\right],
 \label{eq:si_n1_orbit}
\end{equation}
where $E_R^{\mathrm{max}}=2\mu_N^2v^2/m_N$. The unwrapped deflection $\Delta_1$ diverges as $(b/b_1-1)^{-1/2}$ when $b\to b_1^+$.

For classical scattering, we require $\ell=\mu_Nvb>\zeta$, with $\zeta\gg1$, while for the gravitational interaction to be well approximated by its spherically symmetric monopole contribution, we require $r_{\mathrm{min}}^2\gg R_\chi^2,R_N^2$.
For the conditions used in the main text, i.e., $\zeta=10$ and $r_{\mathrm{min}}^2>10R_N^2$, and assuming that the corresponding condition on $R_\chi$ is satisfied, the impact parameter must obey
\begin{equation}
    b>b_{\min}(v)
        \equiv
            \max\!\left\{\frac{10}{\mu_Nv},\sqrt{b_1^2(v)+10R_N^2}\right\}.
    \label{eq:si_n1_bmin}
\end{equation}
For the numerical estimates below, we take $R_N=1.2A_N^{1/3}\,\mathrm{fm}$ and assume $R_\chi\leq R_N$; a larger DM radius can be included by replacing $R_N$ with $\max(R_N,R_\chi)$ in \eqref{eq:si_n1_bmin}. The angular-momentum condition is imposed on each trajectory through $\mu_Nvb$, rather than on the characteristic scale $\mu_Nvb_1$.

Assuming a recoil-energy threshold of $4.9\,\mathrm{keV}$ for xenon-based experiments, a value motivated by the lower edge of the XENON1T single-scatter WIMP search region \cite{XENON:2018voc}, and a paleodetector readout resolution of $\sigma_x=15\,\mathrm{nm}$, condition~\eqref{eq:si_n1_bmin} at $M_{5} \sim3\times 10^{5}\,\mathrm{TeV}$ and $v=220\,\mathrm{km\,s^{-1}}$ does not permit observable recoils within the mass ranges $m_\chi\lesssim10^{19}\,\mathrm{GeV}$ for xenon-based experiments and $m_\chi\lesssim10^{23}\,\mathrm{GeV}$ for paleodetectors. This conclusion remains valid when maximizing the retained recoil energies over the adopted Standard Halo Model speed distribution. It does not exclude potential experimental sensitivity to $n=1$ ADD scattering outside the regime covered by our calculation. Quantitative sensitivity projections in that regime would require a partial-wave treatment where the classical approximation breaks down, with the finite size of the target nuclei included where relevant.

\begin{figure}
    \centering
    \includegraphics[width=0.5\textwidth]
    {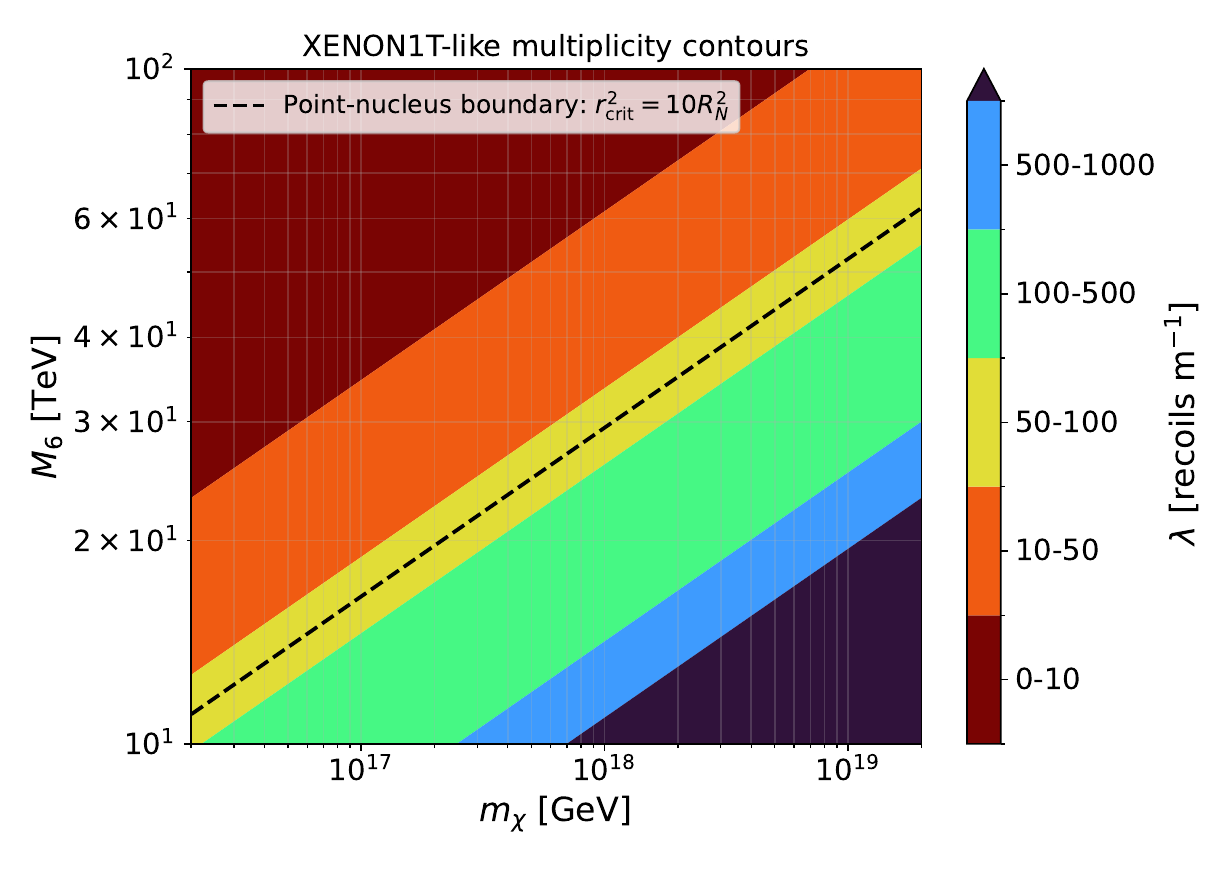}
    \caption{An optimistic scenario for scattering with a horizonless DM object (Section B in the Supporting Information):  Velocity-averaged per-meter recoil multiplicity $\lambda$ for ADD gravitational scattering in a XENON1T-like liquid-xenon target, in the optimistic scenario where every subcritical encounter with a horizonless DM object produces one above-threshold nuclear recoil. Multiplicity contours are shown in the $(m_\chi,M_6)$ plane. Colored regions denote different ranges of $\lambda$. Both exterior trajectories with $b>b_{\rm crit}$ and the assumed contribution from subcritical encounters with $b<b_{\rm crit}$ are included. The calculation assumes $E_{\rm th}=4.9~{\rm keV}$ and the Standard Halo Model velocity distribution~\cite{Baxter:2021pqo}. The dashed black line marks the boundary of the point-nucleus approximation, $r_{\rm crit}^2=10R_N^2$, with this condition satisfied below the line. 
    }
    \label{fig:Multiplicity_contour_optimistic}
\end{figure}

\subsection*{(B) An optimistic scenario for scattering with a horizonless dark matter object}
For $n\geq2$, trajectories with impact parameters below the critical value have no exterior turning point. The nucleus reaches the surface of a compact horizonless DM object, and its subsequent fate depends strongly on the object's internal structure.

To illustrate the largest contribution from such encounters, we count one above-threshold recoil for every subcritical ($b<b_{\mathrm{crit}}$) encounter. We call this the ``optimistic'' scenario.
At fixed incident speed $v$, the additional cross section is the area of the disk $b<b_{\rm crit}(v)$, so that
\begin{equation}
  \sigma_N^{\rm opt}(v;E_{\rm th})
  =\sigma_N^{\rm ext}(v;E_{\rm th})+\pi b_{\rm crit}^2(v),
  \label{eq:si_optimistic_xs}
\end{equation}
where $\sigma_N^{\rm ext}$ is the exterior cross section evaluated as in the main text.
The added term assumes unit probability of producing a signal and does not specify a recoil spectrum. Thus, we cannot project paleodetectors' sensitivity in this optimistic scenario, because their sensitivity depends strongly on the shape of the recoil spectrum.
The unit-probability prescription does not apply to a nucleus captured by a black hole.

Figure~\ref{fig:Multiplicity_contour_optimistic} shows the resulting contours for $n = 2$ in a XENON1T-like target, illustrating the predicted multiplicity, defined as the mean number of recoils per unit path length during a single DM transit, for different DM masses and values of the six-dimensional gravitational scale. At fixed $m_\chi$, both cross-section terms scale as $b_{\rm crit}^2\propto M_6^{-8/3}$, so the additional recoils shift a given multiplicity contour to larger $M_6$ relative to main-text Fig.~2. XENON1T reports its largest signal acceptance at a multiplicity of around $100\,\mathrm{m^{-1}}$, which is achieved at larger values of $M_6$ in the optimistic scenario. Thus, if the additional recoils yield comparable signal acceptance, the optimistic scenario could improve XENON1T's sensitivity to the gravitational scale.

\renewcommand{\bibsection}{\section*{SI References}}

\clearpage
\makeatletter
\immediate\write\@auxout{\string\gdef\string\@extra@binfo{}}
\makeatother
\endgroup

\end{document}